\documentclass[11pt,a4paper]{article}
\ifdefined\pdfoutput\pdfoutput=1\fi
\PassOptionsToPackage{hyperfootnotes=false}{hyperref}
\usepackage{jheppub}
\usepackage{microtype}
\usepackage{slashed}
\usepackage{tikz}
\usetikzlibrary{decorations.pathmorphing,decorations.markings}

\hypersetup{
  pdflang={en},
  pdfauthor={Ruiyu Zhou, Wenzhang Feng, Wei Cheng, Yao Yu},
  pdftitle={Invariant-mass spectra and angular distributions in h -> l- l+ nu\_j anti-nu\_j}
}

\newcommand{\figurepanel}[2][0.325\linewidth]{\includegraphics[width=#1]{figure/#2.pdf}}
\newcommand{\figuretriptych}[3]{\figurepanel{#1}\hfill\figurepanel{#2}\hfill\figurepanel{#3}}

\title{Invariant-mass spectra and angular distributions in $h\to\ell^-\ell^+\nu_j\bar\nu_j$}

\author[a,b,1]{Ruiyu Zhou,\note{Corresponding authors.}}
\author[a]{Wenzhang Feng,}
\author[a,b,1]{Wei Cheng}
\author[a,b,1]{and Yao Yu}

\affiliation[a]{School of Electronic Science and Engineering,\\
  Chongqing University of Posts and Communications, Chongqing 400065, China}
\affiliation[b]{Department of Physics and Chongqing Key Laboratory for Strongly Coupled Physics,\\
  Chongqing University, Chongqing 401331, China}

\emailAdd{zhoury@cqupt.edu.cn}
\emailAdd{292704112@qq.com}
\emailAdd{chengwei@cqupt.edu.cn}
\emailAdd{yuyao@cqupt.edu.cn}

\abstract{%
We study how the invariant mass spectra and angular correlations in $h\to\ell^-\ell^+\nu_j\bar\nu_j$ depend on the strengths, tensor structures, and CP properties of the $hWW$ and $hZZ$ interactions.
Fierz rearrangement organizes the amplitudes into charged-lepton and neutrino pairs. Integrating over the neutrino polar angle and the relative azimuth of the decay planes yields a joint distribution in the dilepton and neutrino-pair invariant masses $T$ and $S$ and the polar-angle cosine $\cos\theta_L$ of the negatively charged lepton in the dilepton rest frame. In the electron and muon final states, $T$ can be reconstructed directly from the measured charged-lepton momenta. We show how future experiments could also measure the distributions in $S$ and $\cos \theta_L$ by independently reconstructing the Higgs four-momentum. The calculation retains charged-lepton masses and finite $W$ and $Z$ widths. The distinct kinematic dependences of the $WW$, $ZZ$, and $WZ$ contributions make the shapes of the distributions sensitive to modifications of both Higgs vertices. The low-$T$ and $Z$-resonance regions offer complementary probes of the strengths and CP-even tensor structures.
Comparing the $\tau$ channel with the $e/\mu$ channels allows us to quantify lepton-mass effects and establish a Standard Model baseline for tests of lepton flavor universality.
Our results identify kinematic regions sensitive to loop corrections and possible BSM couplings, providing a theoretical basis for distinguishing modifications of the $hWW$ and $hZZ$ interactions in differential measurements of Higgs decays.
}

\keywords{four-body Higgs decays, invariant-mass distributions}

\begin{document}
\maketitle
\flushbottom

\section{Introduction}\label{sec:introduction}
The discovery of the Higgs boson~\cite{ATLAS:2012yve,CMS:2012qbp} has prompted extensive studies of its properties. Although measurements of Higgs boson production and decay are broadly consistent with Standard Model (SM) predictions, current experimental uncertainties still leave room for new physics contributions to the Higgs couplings~\cite{ATLAS:2022vkf,CMS:2022dwd}. Even when such contributions have little effect on the integrated decay rate, they can alter the shapes of kinematic distributions. In fully leptonic four-body Higgs decays, dilepton invariant-mass spectra and angular distributions can thus probe the strengths, Lorentz structures, and CP properties of the $hWW$ and $hZZ$ couplings~\cite{Gonzalez-Alonso:2014eva,Bolognesi:2012mm}.

The kinematics of the four-body Higgs decay \(h\to\ell^-\ell^+\nu\bar{\nu}\) are fully specified by five independent kinematic variables. At colliders, however, a complete kinematic reconstruction is challenging because the individual neutrino momenta cannot be determined precisely. We therefore focus on the dilepton invariant mass $T$, the neutrino-pair invariant mass $S$ and $\cos \theta_L$, where $\theta_L$ is the polar angle of the negatively charged lepton in the dilepton rest frame. All three observables are, in principle, experimentally accessible without reconstructing the individual neutrino momenta.

Collider experiments have used kinematic observables in Higgs decays involving neutrinos to probe Higgs boson interactions~\cite{ATLAS:2014aga,CMS:2022uhn,CMS:2024bua}. Motivated by these studies, we analyze the decay dynamics through the triple-differential decay rate in $T$, $S$, and $\cos \theta _L$. Our theoretical predictions for this distribution could be compared with future experimental measurements.

Ref.~\cite{Zhang:2026nao} used the charged-lepton and neutrino pairing for the different-flavor channel. For same-flavor charged leptons, both charged and neutral currents contribute, and their amplitudes interfere when $j=\ell$.
We study how this interference and the sum over
unobserved neutrino flavors affect the dependence of
the spectra on the relative strengths and tensor
structures of the two Higgs vertices.
The dependence on $S$ allows us to resolve the contribution from the $Z$ resonance in the neutrino-pair spectrum even when $T$ is well below $m_Z$. The $\cos\theta_L$ distribution probes angular correlations in the decay. In particular, its response to CP-odd couplings is antisymmetric under $\cos\theta_L\to-\cos\theta_L$, making the resulting angular asymmetry a direct probe of CP violation. The dilepton invariant mass $T$ can be reconstructed directly from the measured charged-lepton momenta. If the Higgs four-momentum is determined independently, $S$ and $\cos\theta_L$ can also be reconstructed without determining the individual neutrino momenta. By exploiting the resonance structure of the invisible system and the charged-lepton angular asymmetry, future measurements of the $S$ and $\cos\theta_L$ distributions could probe the $hWW$ and $hZZ$ couplings beyond what is accessible through the $m_{\ell\ell}$ spectrum alone.

Section~\ref{sec:framework} presents the decay amplitudes, kinematics, and differential decay rate.
Section~\ref{sec:results} discusses the SM distributions, lepton-mass effects, and sensitivity to the $hWW$ and $hZZ$ couplings. Section~\ref{sec:conclusion} summarizes our findings and their experimental implications. Appendices~\ref{app:amplitude-details} and~\ref{app:phase-space} give the amplitude tensors and phase-space normalization, respectively.

\section{Decay amplitudes and differential rates}\label{sec:framework}
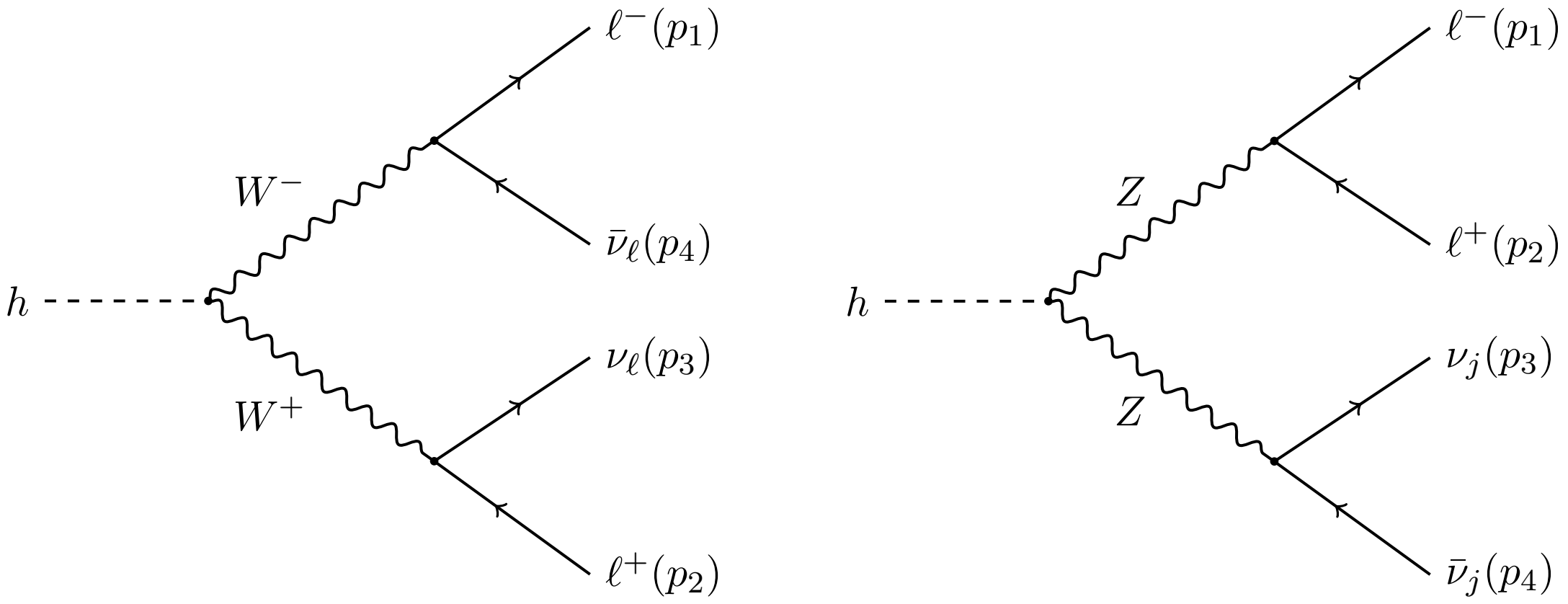
\begin{figure}[tp]
  \centering
  {%
    \begin{minipage}[t]{0.49\textwidth}
\centering
    \begin{tikzpicture}[x=1.43cm,y=1.73cm,line width=0.75pt,
      vector/.style={decorate,decoration={snake,amplitude=0.65mm,segment length=2.8mm}},
      fermion/.style={postaction={decorate},decoration={markings,mark=at position 0.56 with {\arrow{>}}}},
      antifermion/.style={postaction={decorate},decoration={markings,mark=at position 0.44 with {\arrow{<}}}}]
      \draw[dashed] (-1.05,0) node[left] {\(h\)} -- (0,0);
      \draw[vector] (0,0) -- node[above left] {\(W^-\)} (1.45,0.85);
      \draw[vector] (0,0) -- node[below left] {\(W^+\)} (1.45,-0.85);
      \draw[fermion] (1.45,0.85) -- (2.45,1.45) node[right] {\(\ell^-(p_1)\)};
      \draw[antifermion] (1.45,0.85) -- (2.45,0.30) node[right] {\(\bar\nu_\ell(p_4)\)};
      \draw[fermion] (1.45,-0.85) -- (2.45,-0.30) node[right] {\(\nu_\ell(p_3)\)};
      \draw[antifermion] (1.45,-0.85) -- (2.45,-1.45) node[right] {\(\ell^+(p_2)\)};
      \fill (0,0) circle (1.1pt);
      \fill (1.45,0.85) circle (1.1pt);
      \fill (1.45,-0.85) circle (1.1pt);
    \end{tikzpicture}
    \end{minipage}%
  }\hfill
  {%
    \begin{minipage}[t]{0.49\textwidth}
\centering
    \begin{tikzpicture}[x=1.43cm,y=1.73cm,line width=0.75pt,
      vector/.style={decorate,decoration={snake,amplitude=0.65mm,segment length=2.8mm}},
      fermion/.style={postaction={decorate},decoration={markings,mark=at position 0.56 with {\arrow{>}}}},
      antifermion/.style={postaction={decorate},decoration={markings,mark=at position 0.44 with {\arrow{<}}}}]
      \draw[dashed] (-1.05,0) node[left] {\(h\)} -- (0,0);
      \draw[vector] (0,0) -- node[above left] {\(Z\)} (1.45,0.85);
      \draw[vector] (0,0) -- node[below left] {\(Z\)} (1.45,-0.85);
      \draw[fermion] (1.45,0.85) -- (2.45,1.45) node[right] {\(\ell^-(p_1)\)};
      \draw[antifermion] (1.45,0.85) -- (2.45,0.30) node[right] {\(\ell^+(p_2)\)};
      \draw[fermion] (1.45,-0.85) -- (2.45,-0.30) node[right] {\(\nu_j(p_3)\)};
      \draw[antifermion] (1.45,-0.85) -- (2.45,-1.45) node[right] {\(\bar\nu_j(p_4)\)};
      \fill (0,0) circle (1.1pt);
      \fill (1.45,0.85) circle (1.1pt);
      \fill (1.45,-0.85) circle (1.1pt);
    \end{tikzpicture}
    \end{minipage}%
  }
  \caption{Feynman diagrams for \(h\to\ell^-\ell^+\nu_j\bar\nu_j\) via \(WW\) (left) and \(ZZ\) (right). Wavy lines represent intermediate \(W\) or \(Z\) bosons, which may be off shell. Arrows on the fermion lines indicate the direction of fermion flow. For \(j=\ell\), the two diagrams contribute to the same final state and interfere.}
  \label{fig:ww-zz-topologies}
\end{figure}

We restrict our analysis of $h\to\ell^-\ell^+\nu_j\bar\nu_j$ to the two dominant Feynman diagrams shown in figure~\ref{fig:ww-zz-topologies}.
In the charged-current (CC) $WW$ channel,  the neutrino flavor must match that of the charged leptons, whereas in the neutral-current (NC) $ZZ$ channel, the neutrino pair can be of any flavor. The two diagrams can therefore interfere only when $j=\ell$.

Assuming that there are no new propagating states below the Higgs mass, we parametrize the $hWW$ and $hZZ$ vertices in terms of form factors~\cite{Gonzalez-Alonso:2014eva,Zhang:2026nao}. In our numerical analysis, we vary the strengths of the SM-like interactions and the coefficients of the momentum-dependent tensor structures.

The CC and NC amplitudes are, respectively,
\begin{align}
\mathcal A_{\mathrm{CC}}[h\to\ell^-\ell^+\nu_\ell\bar\nu_\ell]
 =i\frac{2m_W^2}{v_F}\bar u(p_1)\gamma_\alpha P_Lv(p_4) \bar u(p_3)\gamma_\beta P_Lv(p_2) \widetilde T_W^{\alpha\beta}(q_{W1},q_{W2}).
\label{eq:amplitude_CC} \\
\mathcal A_{\mathrm{NC}}[h\to\ell^-\ell^+\nu_j\bar\nu_j]
 =i\frac{2m_Z^2}{v_F}\sum_{a=L,R}\bar u(p_1)\gamma_\alpha P_av(p_2)\bar u(p_3)\gamma_\beta P_Lv(p_4)\widetilde T_{Z,a}^{\alpha\beta}(q_{Z1},q_{Z2}).
\label{eq:amplitude_NC}
\end{align}
The intermediate $W$ bosons in the CC process carry four-momenta $q_{W1}=p_1+p_4$ and $q_{W2}=p_2+p_3$, respectively. The corresponding four-momenta of the intermediate $Z$ bosons in the NC process are $q_{Z1}=p_1+p_2$ and $q_{Z2}=p_3+p_4$.
We define the chiral projectors as $P_a=(1-\eta_a\gamma_5)/2$ for $a=L,R$, with $\eta_L=+1$ and $\eta_R=-1$.
The tensors $\widetilde T_W$ and $\widetilde T_{Z,a}$ include the full vector-boson propagators. Before including the propagator numerators, we parametrize the CC and NC tensors as
\begin{align}
T_W^{\alpha\beta}
 = G_1g^{\alpha\beta}
    +\frac{G_3K_{W,3}^{\alpha\beta}+G_4K_{W,4}^{\alpha\beta}}{m_W^2},  \qquad
T_{Z,a}^{\alpha\beta}
 = F_1^ag^{\alpha\beta}
    +\frac{F_3^aK_{Z,3}^{\alpha\beta}+F_4^aK_{Z,4}^{\alpha\beta}}{m_Z^2}.
\label{eq:tensor-decomposition}
\end{align}
The corresponding tensors including the full vector-boson
propagators are given in appendix~\ref{app:amplitude-details}.
The momentum-dependent tensors are
\begin{align}
K_{V,3}^{\alpha\beta}
 = (q_{V1}\cdot q_{V2})g^{\alpha\beta}
    -q_{V2}^{\alpha}q_{V1}^{\beta}, \qquad
K_{V,4}^{\alpha\beta}
 =\epsilon^{\alpha\beta\rho\sigma}q_{V2,\rho}q_{V1,\sigma}.
\label{eq:momentum-tensors}
\end{align}
Here $V=W,Z$ and the tensors $K_{V,3}$ and $K_{V,4}$ are CP even and CP odd, respectively. We use the fixed-width propagator denominator $P_V(q^2)=q^2-m_V^2+i m_V\Gamma_V$~\cite{Denner:1999fixedwidth}. With $P_{Vi}\equiv P_V(q_{Vi}^2)$, the tree-level SM form factors are
\begin{equation}
G_1^{\mathrm{SM}}=\frac{(g_W^\ell)^2}{P_{W1}P_{W2}},\qquad F_1^{a,\mathrm{SM}}=\frac{g_Z^{\ell_a}g_Z^{\nu_L}}{P_{Z1}P_{Z2}}.
\end{equation}
In the presence of effective couplings, the form factors in eq.~\eqref{eq:tensor-decomposition} become
\begin{align}
G_1=&\kappa_{WW}G_1^{\mathrm{SM}}+\frac{\epsilon_{W\ell}^*}{m_W^2}\frac{g_W^\ell}{P_{W2}}+\frac{\epsilon_{W\ell}}{m_W^2}\frac{g_W^\ell}{P_{W1}},
&G_3=&\epsilon_{WW}G_1^{\mathrm{SM}}, &G_4=&\epsilon_{WW}^{\mathrm{CP}}G_1^{\mathrm{SM}},\\[2mm]
F_1^a=&\kappa_{ZZ}F_1^{a,\mathrm{SM}}+\frac{\epsilon_{Z\ell_a}}{m_Z^2}\frac{g_Z^{\nu_L}}{P_{Z2}}+\frac{\epsilon_{Z\nu_L}}{m_Z^2}\frac{g_Z^{\ell_a}}{P_{Z1}},
&F_3^a=&\epsilon_{ZZ}F_1^{a,\mathrm{SM}},
&F_4^a=&\epsilon_{ZZ}^{\mathrm{CP}}F_1^{a,\mathrm{SM}}, a=L,R.
\label{eq:form-factors}
\end{align}

The terms describe contributions from the $hVV$ and $hVff$ vertices, respectively. In our numerical analysis, we focus on modifications of the $hVV$ interactions and set $\epsilon_{W\ell}=\epsilon_{Z\ell_L}=\epsilon_{Z\ell_R}=\epsilon_{Z\nu_L}=0$. The corrections associated with these four parameters exhibit a dependence on $S$, $T$, and $\cos \theta_L$ similar to that of the tree-level SM contribution. This similarity makes it difficult to distinguish these corrections from the dominant SM contribution using the measured kinematic distributions.

The three dimensionless coefficients $\kappa_{VV}$, $\epsilon_{VV}$, and $\epsilon_{VV}^{\mathrm{CP}}$ parametrize the strength of the SM-like $hVV$ interaction and the CP-even and CP-odd momentum-dependent tensor structures, respectively. We take $\kappa_{VV}$ to be real and vary the real and imaginary parts of each tensor coupling independently. The SM limit is recovered for $\kappa_{VV}=1$ and $\epsilon_{VV}=\epsilon_{VV}^{\mathrm{CP}}=0$.

A Fierz rearrangement of the CC spinor chains allows us to express both amplitudes in terms of charged-lepton and neutrino pairs~\cite{Zhang:2026nao,Pal:2007dc,Nishi:2004st}. The CC and NC amplitudes then share the same neutrino current $\bar u(p_3)\gamma_\mu P_L v(p_4)$. With the tensor indices displayed explicitly, the CC amplitude takes the form
\begin{equation}
\begin{aligned}
\mathcal A_{\mathrm{CC}}^{\mathrm{Fierz}}[h\to\ell^-\ell^+\nu_\ell\bar\nu_\ell]=i\frac{m_W^2}{v_F}\bar u(p_1)\gamma_\alpha\gamma^\mu\gamma_\beta P_Lv(p_2)\bar u(p_3)\gamma_\mu P_Lv(p_4) \widetilde T_W^{\alpha\beta}(q_{W1},q_{W2}).
\end{aligned}
\label{eq:CC_fierz}
\end{equation}

\begin{figure}[tp]
  \centering
  \includegraphics[width=0.8\textwidth]{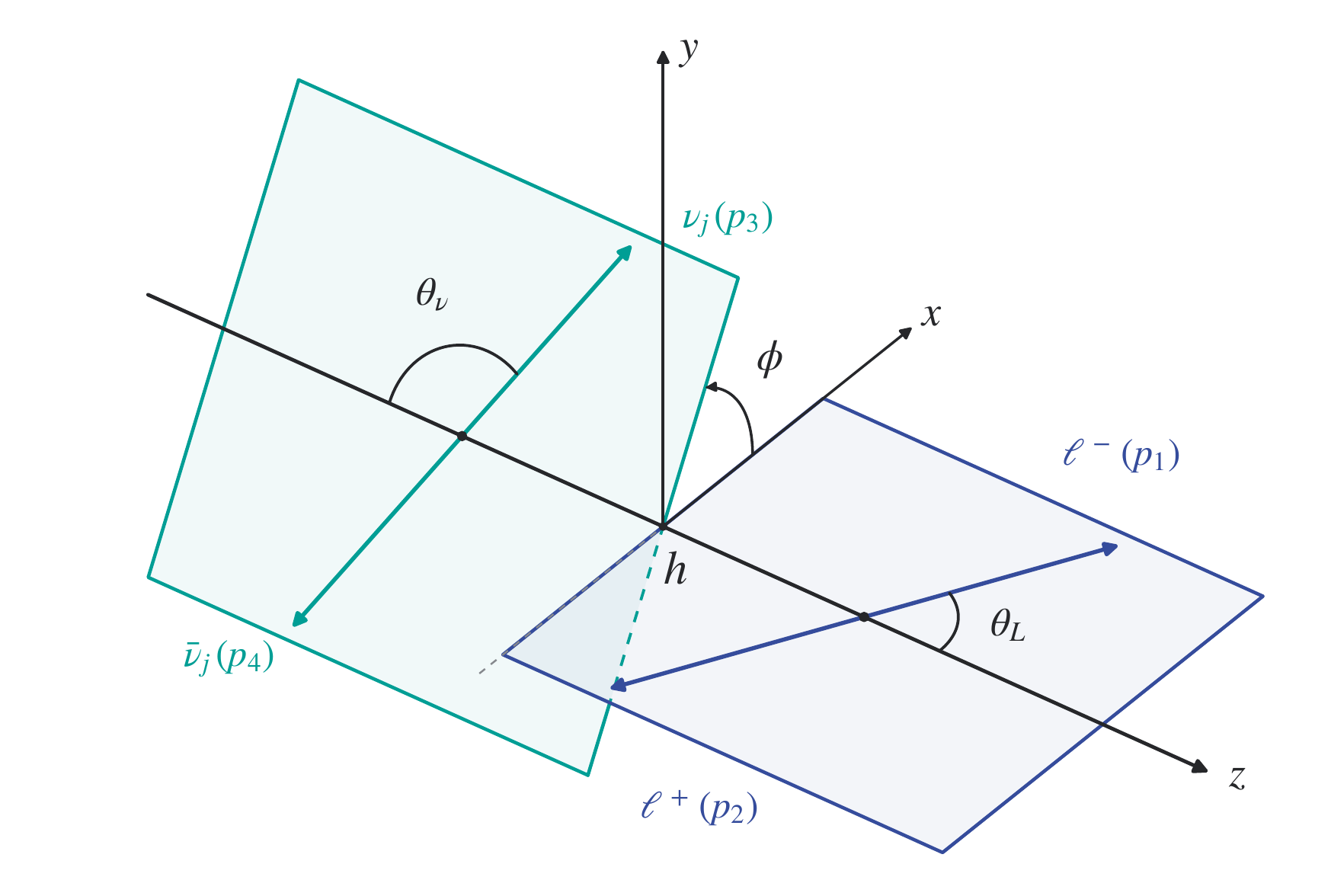}
  \caption{Decay planes and angles in \(h\to\ell^-\ell^+\nu_j\bar\nu_j\). The blue and green planes contain the charged-lepton and neutrino pairs, respectively. The polar angles are measured in the respective pair rest frames relative to each pair's flight direction in the Higgs rest frame. The arrow for \(\phi\) indicates the positive azimuthal direction.}
  \label{fig:decay-angles}
\end{figure}

For the charged-lepton and neutrino pairs, we define the sums and differences of the constituent four-momenta and the pair invariant masses by
\begin{align}
k=p_1+p_2, \quad, r=p_3+p_4, \quad T=\sqrt{k^2}, \quad \Delta_\ell=p_1-p_2,
 S=\sqrt{r^2}, \quad \Delta_\nu=p_3-p_4.
\label{eq:coordinates}
\end{align}
Following the conventions of ref.~\cite{Zhang:2026nao}, we choose the positive $z$ axis along the dilepton momentum in the Higgs rest frame, as shown in figure~\ref{fig:decay-angles}. In this frame, the Higgs four-momentum is $P=k+r=(m_h,\boldsymbol{0})$, with $\boldsymbol{k}=p\hat{\boldsymbol{z}}$ and $\boldsymbol{r}=-p\hat{\boldsymbol{z}}$. In the dilepton rest frame, $\theta_L$ is the polar angle of the negatively charged lepton with respect to the $+z$ axis. In the neutrino-pair rest frame, $\theta_\nu$ is the polar angle of the neutrino with respect to the $-z$ axis.

We choose the positive $x$ axis along the transverse component of the $\ell^-$ momentum so that the charged-lepton decay plane coincides with the $xz$ plane. The relative orientation of the two decay planes is specified by the azimuthal angle $\phi$ of the neutrino momentum, measured from $+x$ toward $+y$ about the $+z$ axis.

The four-momentum differences in the respective pair rest frames are
\begin{align}
\left.\Delta_\ell^\mu\right|_{k\text{ rest}}&=
       (0,\,2p_\ell \sin \theta_L,\,0,\,2p_\ell \cos \theta_L), \\
\left.\Delta_\nu^\mu\right|_{r\text{ rest}}&=
       (0,\,2p_\nu \sin\theta_\nu\cos\phi,\,2p_\nu \sin\theta_\nu\sin\phi,\,-2p_\nu \cos \theta_\nu).
\label{eq:momenta}
\end{align}

Here $p$ denotes the magnitude of the three-momentum of either pair in the Higgs rest frame. The quantities $p_\ell$ and $p_\nu$ denote the corresponding magnitudes for a charged lepton and a neutrino in their respective pair rest frames. Two-body kinematics gives
\begin{equation}
\begin{aligned}
p&=\frac{\sqrt{\lambda(m_h^2,T^2,S^2)}}{2m_h},
 &\beta_\ell&=\sqrt{1-\frac{4m_\ell^2}{T^2}},& p_\ell&=\frac{T\beta_\ell}{2},\\ E_k&=\frac{m_h^2+T^2-S^2}{2m_h}, &E_r&=\frac{m_h^2-T^2+S^2}{2m_h}, .
\end{aligned}
\label{eq:kinematics}
\end{equation}
Here $\lambda(a,b,c)=(a-b-c)^2-4bc$. Boosting the charged-lepton and neutrino pairs along $+z$ and $-z$, respectively, gives the four-momentum differences in the Higgs rest frame
\begin{align}
\Delta_\ell^\mu&=(p\beta_\ell \cos\theta_L,\,T\beta_\ell \sin\theta_L,\,0,\,E_k\beta_\ell \cos\theta_L),\\
\Delta_\nu^\mu&=(p\cos \theta_\nu,\,S \sin\theta_\nu\cos\phi,\,S \sin\theta_\nu\sin\phi,\,-E_r \cos\theta_\nu),
\label{eq:boosted-momenta}
\end{align}
where $k=(E_k,0,0,p)$ and $r=(E_r,0,0,-p)$.
The scalar products and the pseudoscalar contraction entering the squared amplitude are
\begin{equation}
\label{eq:kinematic-contractions}
\begin{gathered}
\begin{aligned}
k\cdot r &= \frac{m_h^2-T^2-S^2}{2},
& k\cdot\Delta_\nu &= m_h p\cos\theta_\nu,
& \Delta_\ell\cdot r &= m_h p\beta_\ell\cos\theta_L,
\\[2pt]
k\cdot\Delta_\ell &= r\cdot\Delta_\nu = 0,
& \Delta_\ell^2 &= -T^2\beta_\ell^2,
& \Delta_\nu^2 &= -S^2,
\end{aligned}\\[4pt]
\begin{aligned}
\Delta_\ell\cdot\Delta_\nu
  &= (k\cdot r)\beta_\ell\cos\theta_L\cos\theta_\nu
     - ST\beta_\ell\sin\theta_L\sin\theta_\nu\cos\phi,
\\
\epsilon_{\mu\nu\rho\sigma}
k^\mu\Delta_\ell^\nu r^\rho\Delta_\nu^\sigma
  &= -m_h pST\beta_\ell
     \sin\theta_L\sin\theta_\nu\sin\phi.
\end{aligned}
\end{gathered}
\end{equation}

For the NC process, the squared four-momenta of the two $Z$ bosons are determined solely by the pair masses,
$q_{Z1}^2=T^2$ and $q_{Z2}^2=S^2$.
In the CC process, by contrast, each $W$ boson couples to one fermion from each pair. Its squared four-momentum therefore also depends on the angular variables $\cos\theta_L$,
$\cos\theta_\nu$, and $\phi$.
As shown in eq.~\eqref{eq:kinematic-contractions}, the scalar product depends on $\phi$ through $\cos\phi$, whereas the pseudoscalar contraction is proportional to $\sin\phi$ and is therefore odd under $\phi\to-\phi$.

In the $e/\mu$ channels, the dilepton invariant mass $T=\sqrt{(p_1+p_2)^2}$ is directly accessible from the measured charged-lepton momenta. Reconstructing either the Higgs four-momentum $P$ or the total invisible four-momentum $r$ allows one to determine $S=\sqrt{(P-k)^2}$ and for $p\beta_\ell>0$, $u=P\cdot\Delta_\ell/(m_hp\beta_\ell)$. The sign of $u$ indicates which charged lepton is more energetic in the Higgs rest frame.

For $j=\ell$, accounting for the relative minus sign from fermion exchange, the sum of the CC and NC amplitudes reads~\cite{Gonzalez-Alonso:2014eva,Bredenstein:2006rh}
\begin{align}
\mathcal M
 &=i\bigl[\bar u(p_3)\gamma_\mu P_Lv(p_4)\bigr]\bar u(p_1)(\mathcal O_W^\mu+\mathcal O_Z^\mu)v(p_2),\\
\mathcal O_W^\mu
 &=-\frac{m_W^2}{v_F}\widetilde T_W^{\alpha\beta}
        \gamma_\alpha\gamma^\mu\gamma_\beta P_L, \quad
\mathcal O_Z^\mu
 =\frac{2m_Z^2}{v_F}\sum_{a=L,R}\widetilde T_{Z,a}^{\alpha\mu}\gamma_\alpha P_a.
\label{eq:coherent-amplitude}
\end{align}

For $j=\ell$, the spin-summed squared amplitude reads
\begin{align}
\mathcal K&=\mathcal K_{WW}+\mathcal K_{ZZ}+\mathcal K_{WZ},\\
\mathcal K_{WZ}&=2\operatorname{Re}
\mathcal I[\mathcal O_W,\mathcal O_Z],
\mathcal K_{VV}=\mathcal I[\mathcal O_V,\mathcal O_V],
\qquad V=W,Z,
\label{eq:amplitude-square}
\end{align}
where the spin sum $\mathcal I$ is defined in
eq.~\eqref{eq:spin-traces}.
In the massless limit, the CC amplitude interferes only with the left-handed component of the NC amplitude. A nonzero charged-lepton mass induces left--right interference proportional to $m_\ell^2$, as shown in eq.~\eqref{eq:charged-lepton-tensor}.
Defining $c_W=2m_W^2G_1^{\mathrm{SM}}/v_F$ and $c_Z^a=2m_Z^2F_1^{a,\mathrm{SM}}/v_F$, the squared SM amplitude reduces in the massless limit to
\begin{equation}
\begin{aligned}
\mathcal K^{\mathrm{SM}}\big|_{m_\ell=0}
=16\Bigl[(p_1\cdot p_3)(p_2\cdot p_4)|c_W+c_Z^L|^2+(p_1\cdot p_4)(p_2\cdot p_3)|c_Z^R|^2\Bigr].
\end{aligned}
\label{eq:massless-sm-square}
\end{equation}
The finite-mass expression is given in eq.~\eqref{eq:analytic-spin-contraction}.

To study the sensitivity of the decay to modifications of the $hVV$ interactions, we expand the decay amplitude about its tree-level SM value, $\mathcal M=\mathcal M_{\mathrm{SM}}+\delta\mathcal M$. The squared amplitude at leading order in the effective couplings reads~\cite{Zhang:2026nao}
\begin{equation}
|\mathcal M|^2
=|\mathcal M_{\mathrm{SM}}|^2
+2\operatorname{Re}(\delta\mathcal M\,\mathcal M_{\mathrm{SM}}^*)
+O(|\delta\mathcal M|^2).
\label{eq:linear-square}
\end{equation}
For $j=\ell$, modifications of either the $hWW$ or $hZZ$ interaction affect both the corresponding squared-amplitude
contribution and the CC--NC interference.

Integrating over the overall orientation of the final state, the five-fold differential decay rate for $j=\ell$ reads
\begin{align}
\frac{d^5\Gamma^{(\ell)}}
{dS\,dT\,d\cos\theta_L\,d\cos\theta_\nu\,d\phi}
=J(S,T)\,\mathcal K,\qquad
J(S,T)=\frac{ST\beta_\ell p}{(4\pi)^6 m_h^2}.
\label{eq:fivefold-width}
\end{align}
Here $\mathcal K$ is the squared amplitude given in eq.~\eqref{eq:amplitude-square}. The phase-space factor $J(S,T)$ vanishes at the dilepton threshold $T=2m_\ell$ and the kinematic boundary $S+T=m_h$ due to the factors $\beta_\ell$ and $p$, respectively.

The physical ranges are $2m_\ell\le T\le m_h$, $0\le S\le m_h-T$, $-1\le \cos\theta_L,\cos\theta_\nu\le1$, and $0\le\phi<2\pi$. The phase-space measure is derived in appendix~\ref{app:phase-space}.

For each neutrino flavor $j$, integration over the remaining four kinematic variables gives the differential decay rate
\begin{equation}
D^{(j)}(X)\equiv\frac{d\Gamma^{(j)}}{dX},
\qquad X\in\{S,T,\cos\theta_L\}.
\label{eq:projection}
\end{equation}
For massless neutrinos and flavor-universal NC couplings, the spectrum summed over neutrino flavors reads
\begin{equation}
\begin{aligned}
D_{\mathrm{incl}}(X)=\sum_{j=e,\mu,\tau}D^{(j)}(X)=D_{WW}(X)+D_{ZZ}(X)+D_{WZ}(X).
\end{aligned}
\label{eq:inclusive-projection}
\end{equation}
The differential branching ratios are obtained by normalizing the corresponding differential decay rates to $\Gamma_h^{\mathrm{ref}}=4.07\,\mathrm{MeV}$~\cite{Denner:2011mq}.

\section{Numerical results and discussion}
\label{sec:results}

\begin{figure}[tp]
  \centering
  \figuretriptych{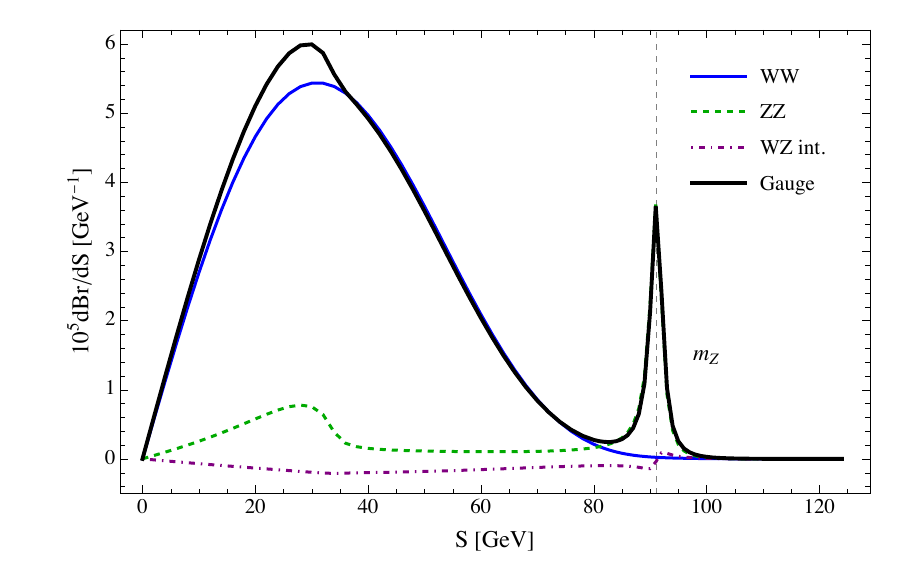}{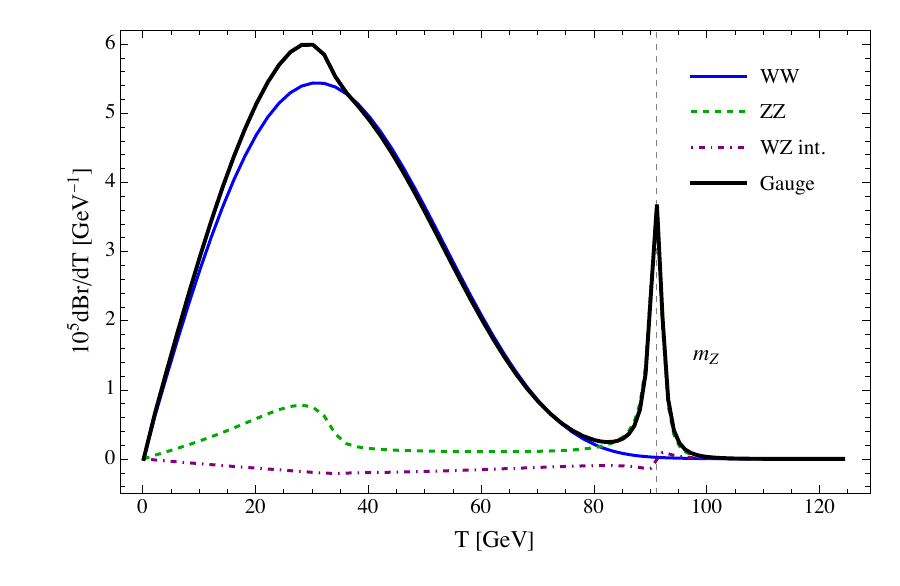}{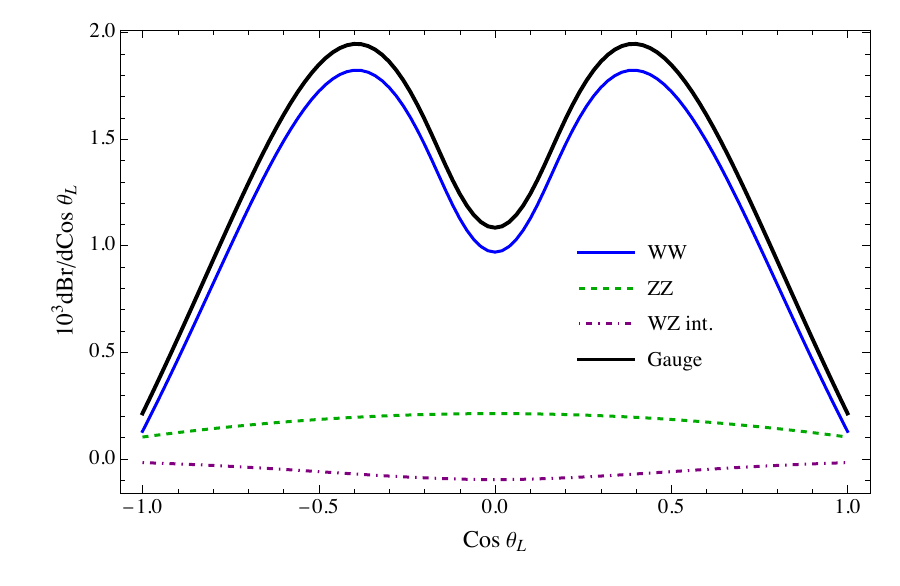}
\caption{SM differential branching ratios in the muon channel calculated in the fixed-width scheme.   The panels show the distributions in $S$, $T$, and $u$, from left to right. The solid blue, dashed green, and dash-dotted purple curves represent the $WW$ contribution, the $ZZ$ contribution summed over the three neutrino flavors, and the $WZ$ interference, respectively. The solid black curve (Gauge) represents their sum.}
  \label{fig:muon-mass}
\end{figure}

Figure~\ref{fig:muon-mass} shows the differential branching ratios in $S$, $T$, and $\cos\theta_L$ for the muon channel. The $WW$ contribution exhibits a broad peak around $30\,\mathrm{GeV}$ in both mass distributions. Since the $W$ propagators depend on both pair masses and the decay angles, integration over the remaining kinematic variables spreads the resonant contribution over a broad mass range.

The $ZZ$ contribution exhibits distinct peaks at $S\simeq m_Z$ and $T\simeq m_Z$, corresponding to the invisible and charged-lepton decays of a resonant $Z$ boson, respectively. When one pair is near the $Z$ resonance, the kinematic constraint $S+T\le m_h$ restricts the other pair mass to values below approximately $m_h-m_Z\simeq34\,\mathrm{GeV}$, giving rise to the low-mass enhancement in both distributions. Destructive $WZ$ interference reduces the total rate over part of the mass range above the broad $WW$ peak. Near the $Z$ resonance, the interference changes sign as the relative phase of the propagators varies.

In the limit of massless final-state leptons, the phase space and the squared amplitude are invariant under the exchange of the charged-lepton and neutrino pairs, resulting in identical $S$ and $T$ distributions. The finite muon mass breaks this symmetry, most visibly near the dilepton threshold $T=2m_\mu$. The two distributions remain nearly identical around the broad $WW$ peak and the $Z$ resonance.

The angular distribution in the right panel of figure~\ref{fig:muon-mass} exhibits two peaks at $\cos\theta_L\simeq\pm0.4$. This structure arises from the interplay between the left-handed current and the resonance conditions of the $W$ propagators. Replacing the momentum-dependent $W$ propagator factors
with constants in the massless limit shifts the maximum to $\cos\theta_L=0$. The $ZZ$ contribution is nearly flat across the central region, whereas destructive $WZ$ interference deepens the minimum at $\cos\theta_L=0$.
The double-peak structure therefore originates from the $WW$ contribution and is further enhanced by interference.

The comparison between the $\tau$ and $e/\mu$ channels allows us to identify kinematic regions sensitive to lepton-mass effects and provides an SM reference for tests of lepton flavor universality.
These effects are particularly pronounced when the invariant mass of the fermion pair produced by an
intermediate gauge boson approaches its threshold~\cite{Berge:2015leptonmass,Kniehl:2012rz}.

\begin{figure}[tp]
  \centering
  \figuretriptych{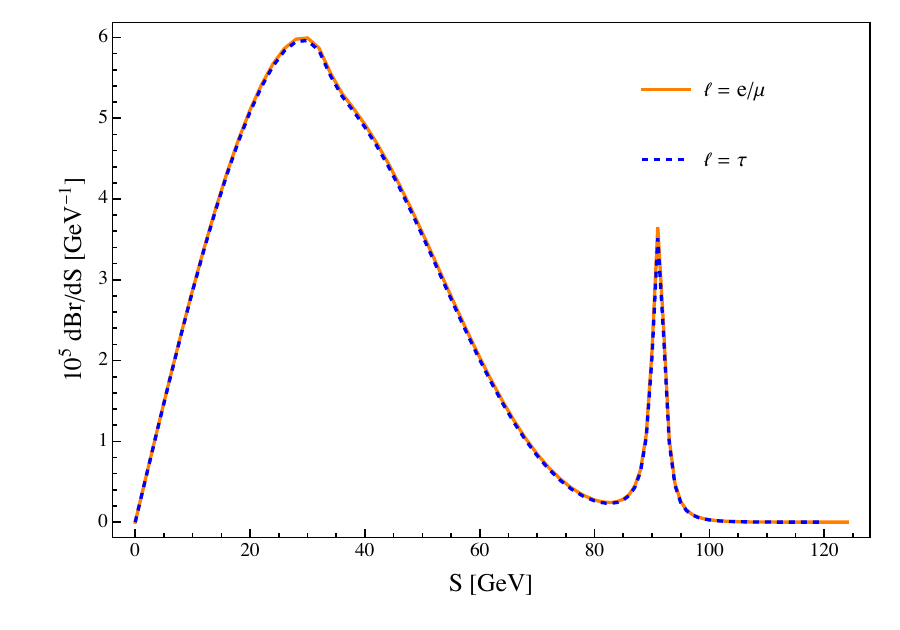}{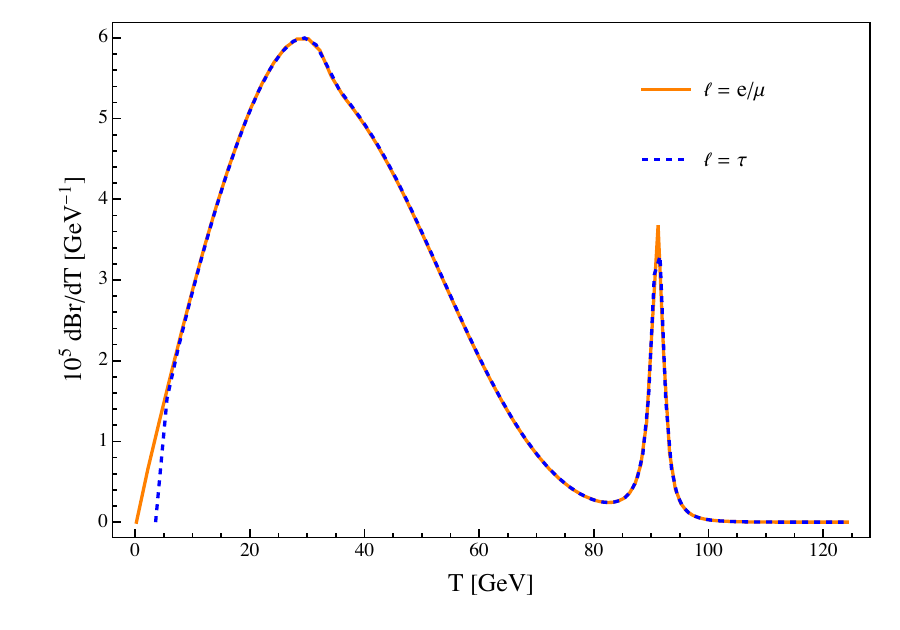}{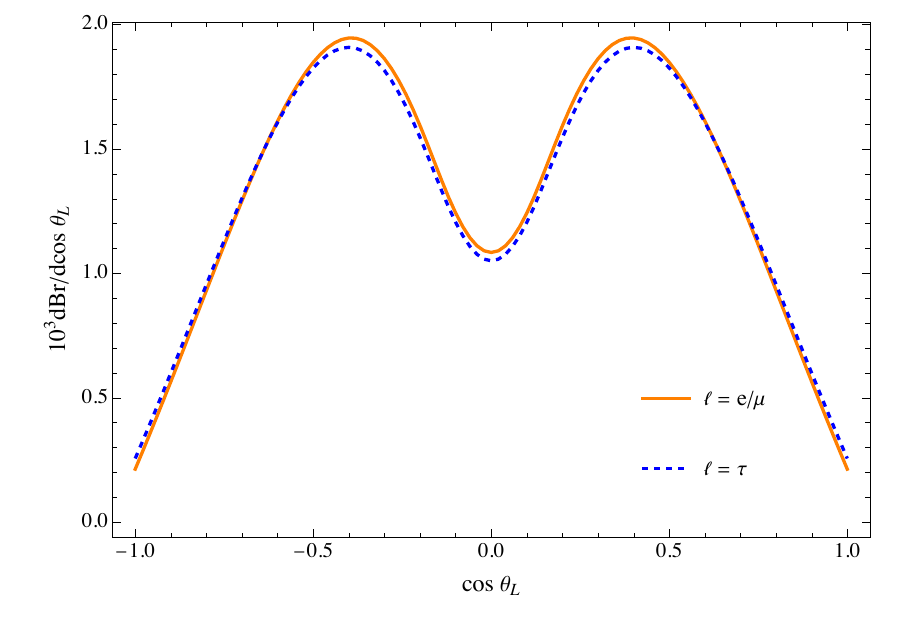}
  \caption{SM differential branching ratios in $S$, $T$, and $u$, calculated in the fixed-width scheme. The solid orange curves represent the light-lepton channel evaluated with $m_\mu$ (labeled $e/\mu$), while the dashed blue curves represent the $\tau$ channel.}
  \label{fig:mass-comparison}
\end{figure}

As shown in figure~\ref{fig:mass-comparison}, the mass distributions in the $\tau$ and $e/\mu$ channels exhibit similar shapes around both the broad $WW$ peak and the $Z$ resonance. The most pronounced difference in the $T$ distribution occurs near the dilepton threshold $T=2m_\tau$. The higher threshold in the $\tau$ channel also reduces the upper limit of the neutrino-pair invariant mass, $S_{\max}=m_h-2m_\ell$.

The angular distributions in the two channels are also similar, with larger relative differences near $|\cos\theta_L|=1$. At fixed $S$ and $T$, the smaller value of $\beta_\ell$ in the $\tau$ channel reduces both the phase-space weight $J(S,T)$ and the charged-lepton energy difference $|E_1-E_2|=p\beta_\ell|\cos\theta_L|$.
The lepton mass also enters the fermion traces and the lepton--neutrino invariant masses in the $W$ propagators.

We investigate the sensitivity of the mass and angular distributions to modifications of the \(hWW\) and \(hZZ\) interactions. Let \(\xi\) denote the shift of a single coupling component from its SM value, i.e. \(\xi=\kappa_{VV}-1\) or the real/imaginary part of \(\epsilon_{VV}\) and \(\epsilon_{VV}^{\mathrm{CP}}\). We define the normalized deviation \(\delta_{\mathrm{Br}}(X;\xi)\) and the \(R_\xi(X)\) of the differential branching ratio as
\begin{align}
\delta_{\mathrm{Br}}(X;\xi) &= \frac{D_{\mathrm{incl}}(X;\xi) -D_{\mathrm{incl},\mathrm{SM}}(X)} {D_{\mathrm{incl},\mathrm{SM}}(X)}, \\
R_\xi(X) &= \frac{1}{\xi}\,\delta_{\mathrm{Br}}(X;\xi) \quad (\xi\ne0).
\label{eq:np-response}
\end{align}
The quantity \(R_\xi(X)\) characterizes the relative shift in the differential decay rate per unit coupling modification, thereby quantifying the sensitivity to loop corrections and possible BSM couplings.

\begin{figure}[tp]
  \centering
  \figuretriptych{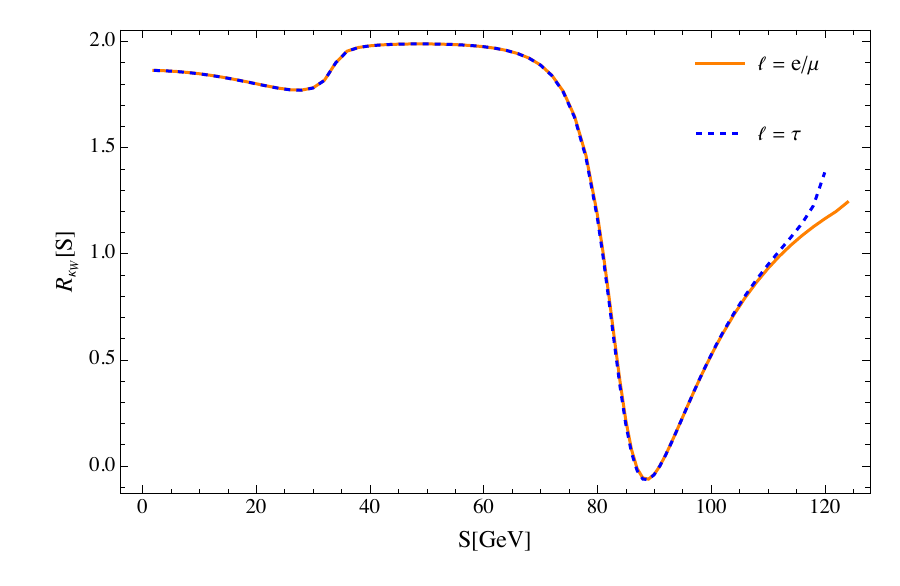}{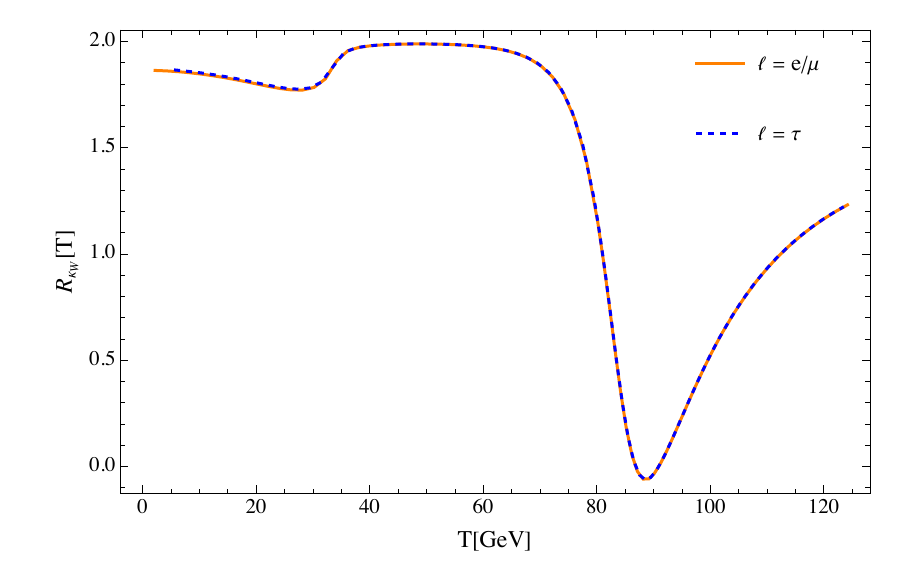}{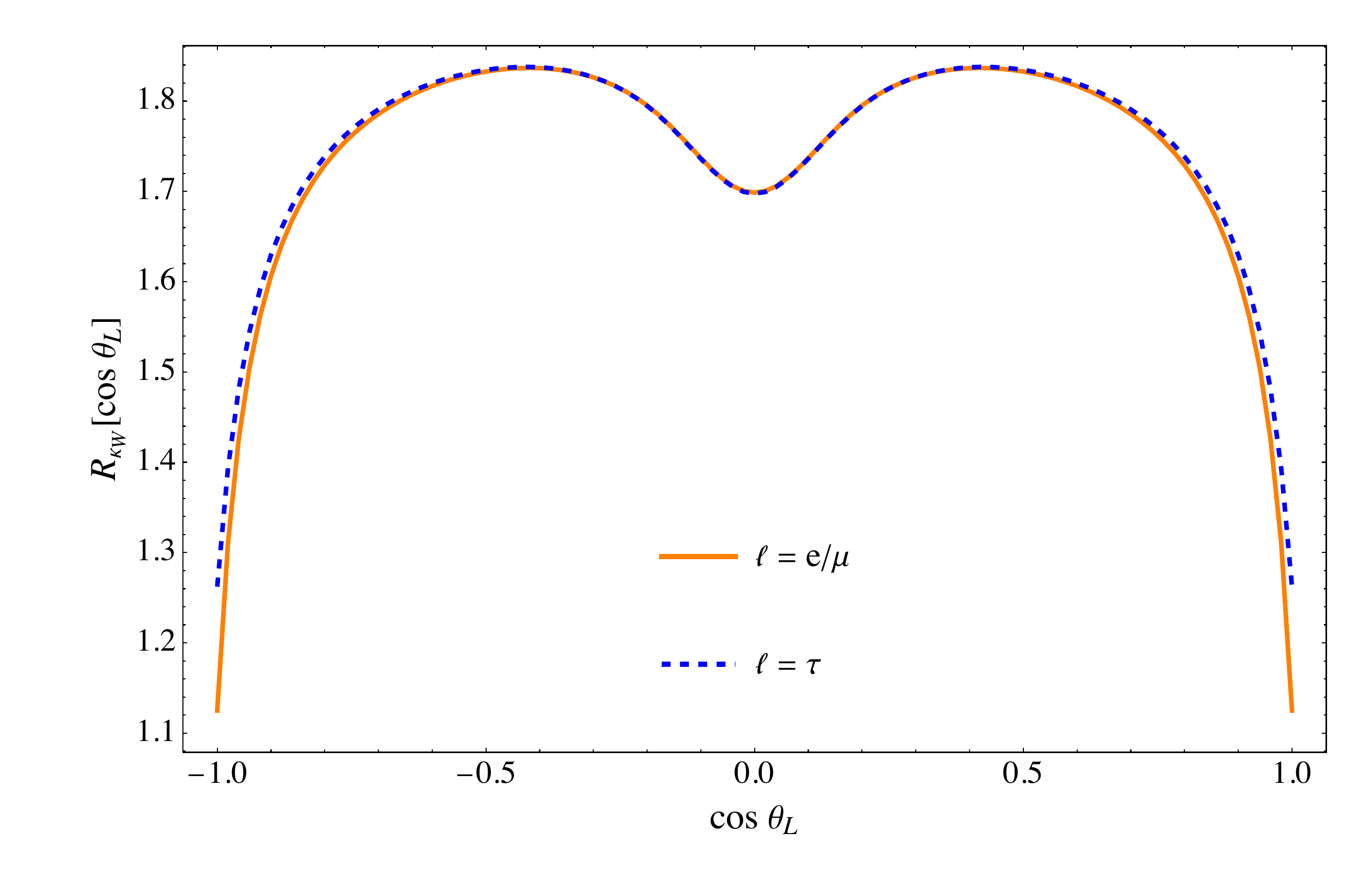}
  \caption{Responses of the \(S\), \(T\), and \(u\) distributions to \(\delta\kappa_{WW}\).}
  \label{fig:kappa-w-stu}
\end{figure}

\begin{figure}[tp]
  \centering
  \figuretriptych{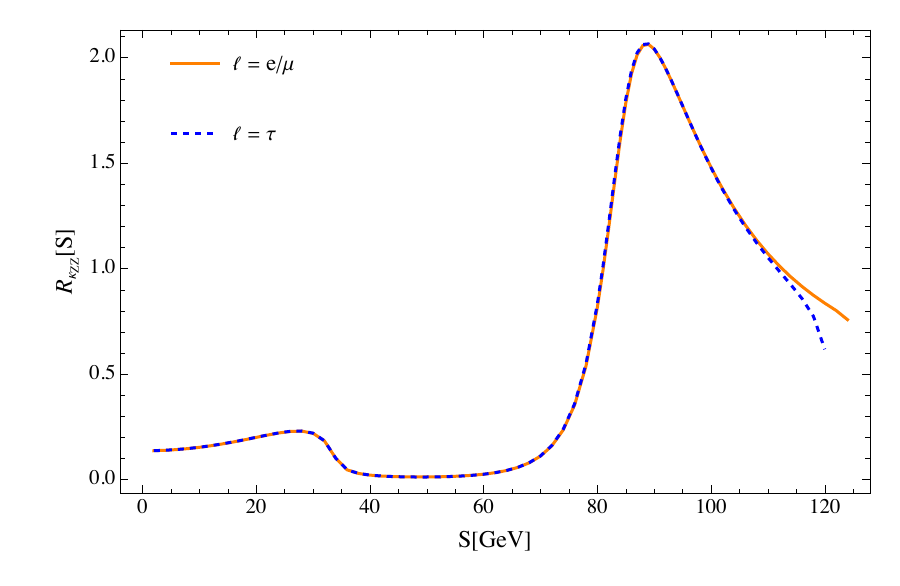}{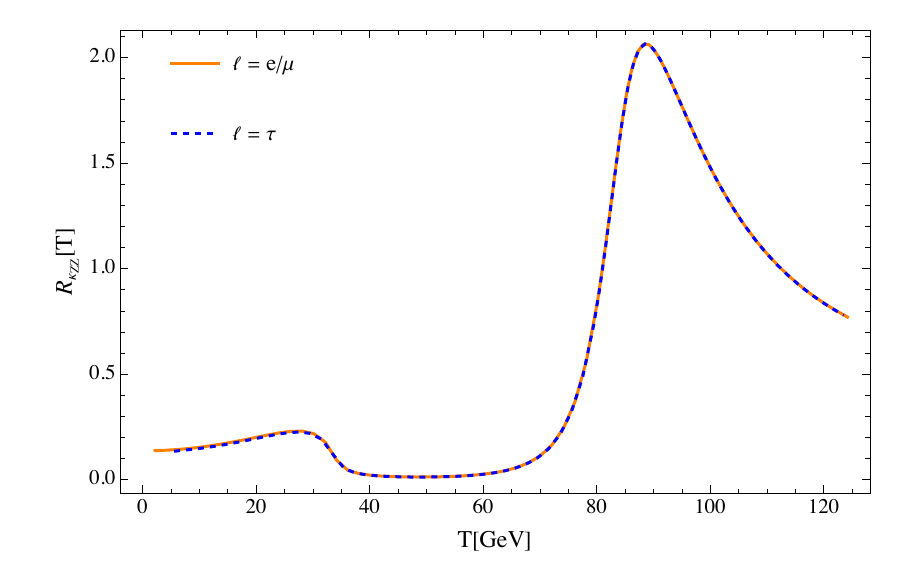}{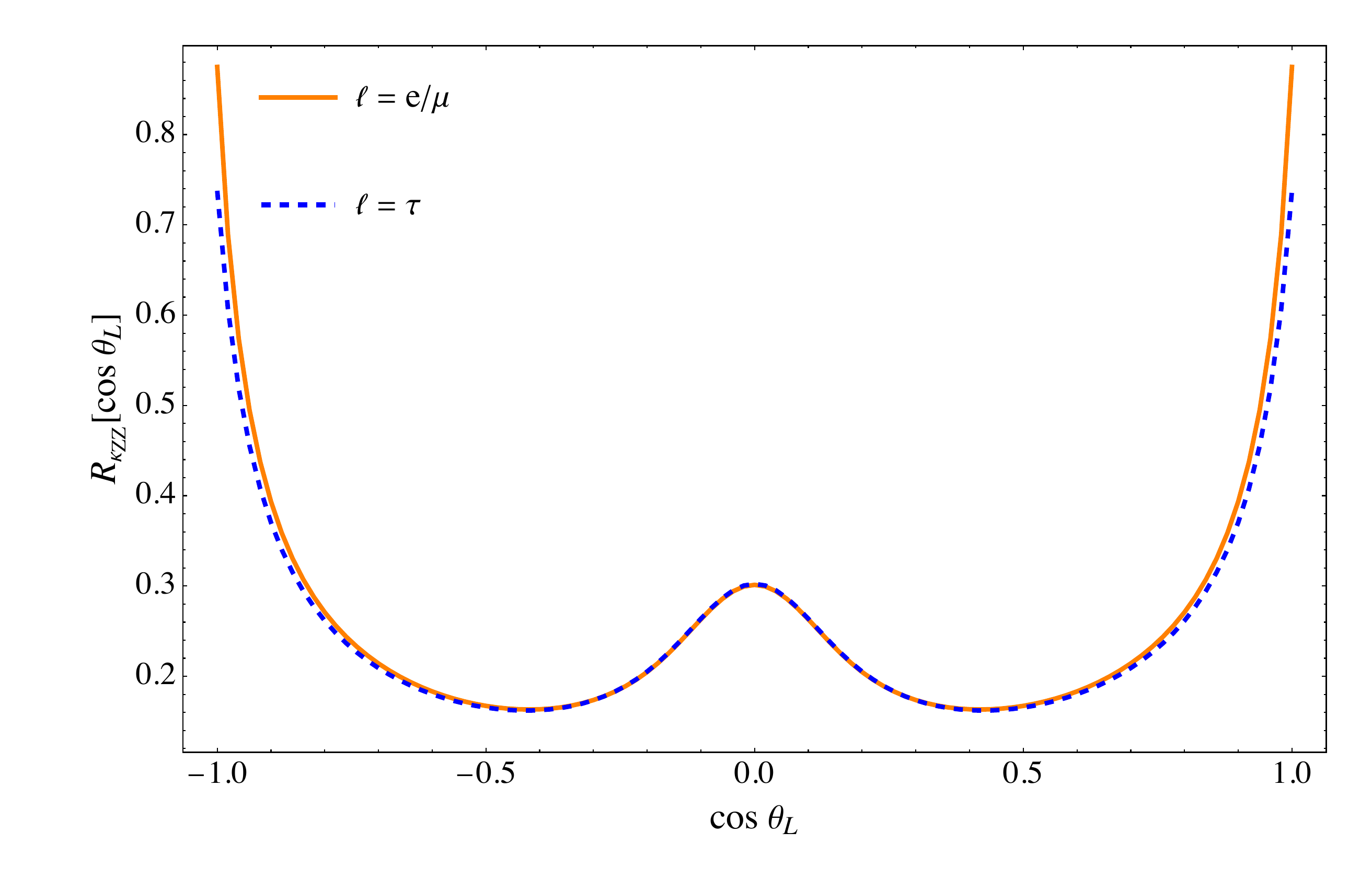}
  \caption{Same as figure~\ref{fig:kappa-w-stu}, but for \(\delta\kappa_{ZZ}\).}
  \label{fig:kappa-z-stu}
\end{figure}

In the different-flavor final state considered in ref.~\cite{Zhang:2026nao}, $\kappa_{WW}$ enters only as an overall normalization factor. In the same-flavor channel, the distinct kinematic dependences of the $WW$, $ZZ$, and $WZ$ contributions make the shapes of the distributions sensitive to both $\kappa_{WW}$ and $\kappa_{ZZ}$, offering a means to distinguish modifications of the $hWW$ and $hZZ$ interactions.

Figures~\ref{fig:kappa-w-stu} and~\ref{fig:kappa-z-stu} show that both mass spectra are most sensitive to $\kappa_{WW}$ between 40 and 70 GeV and to $\kappa_{ZZ}$ near the $Z$ resonance.
Just below the pole, increasing $\kappa_{ZZ}$ raises the differential rate, while increasing $\kappa_{WW}$ suppresses it through WW--ZZ interference. The $S$ spectra show a flavor dependence mainly at large $S$, where the $\tau$ channel responds more strongly to $\kappa_{WW}$ and more weakly to $\kappa_{ZZ}$ than the $e/\mu$ channel. In the angular  distribution, the $\kappa_{WW}$ response peaks near $|\cos\theta_L|=0.4$ and decreases toward $|\cos\theta_L|=1$. The $\kappa_{ZZ}$ response
has a minimum near $|\cos\theta_L|=0.4$ and rises toward the endpoints.
\begin{figure}[tp]
  \centering
  \figuretriptych{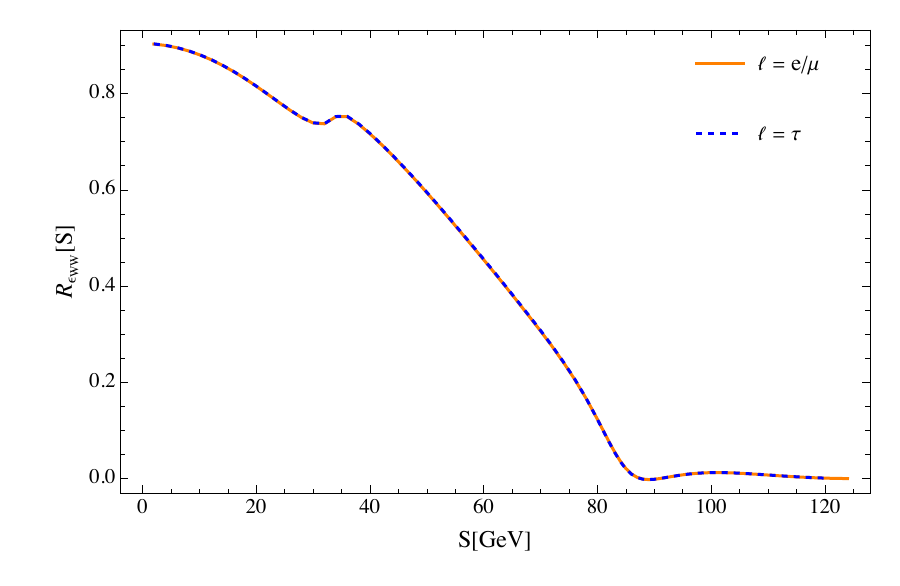}{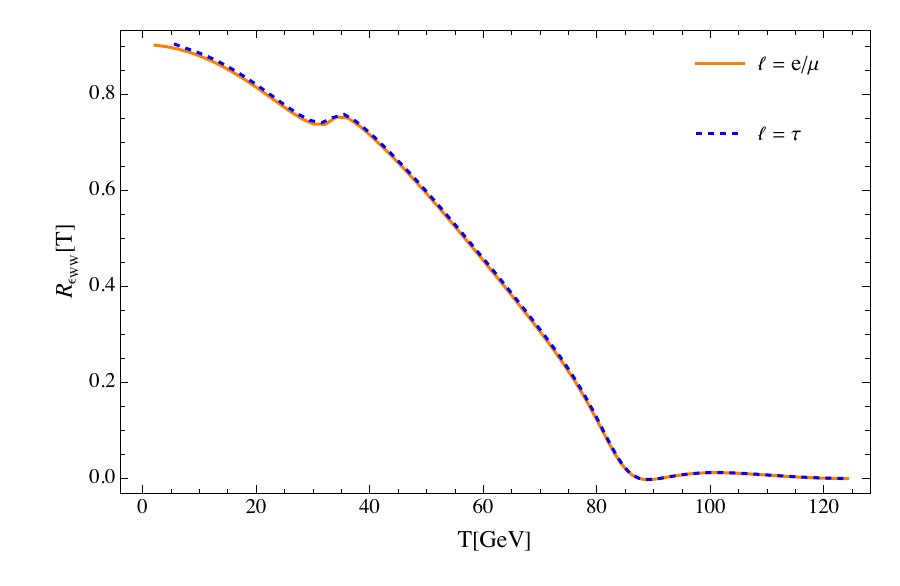}{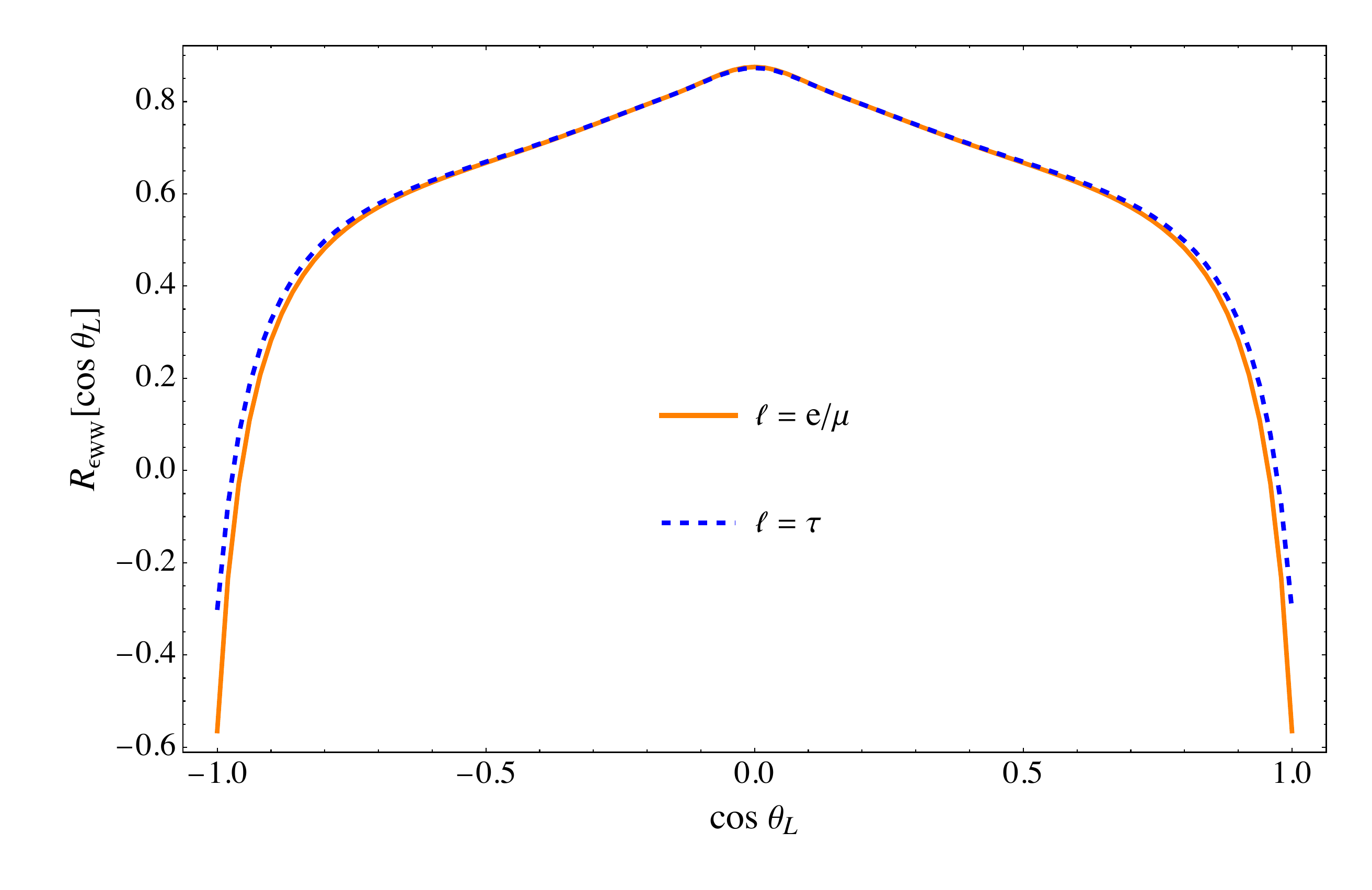}
  \caption{Same as figure~\ref{fig:kappa-w-stu}, but for $\operatorname{Re}\epsilon_{WW}$.}
  \label{fig:ww-even-re-stu}
\end{figure}

\begin{figure}[tp]
  \centering
  \figuretriptych{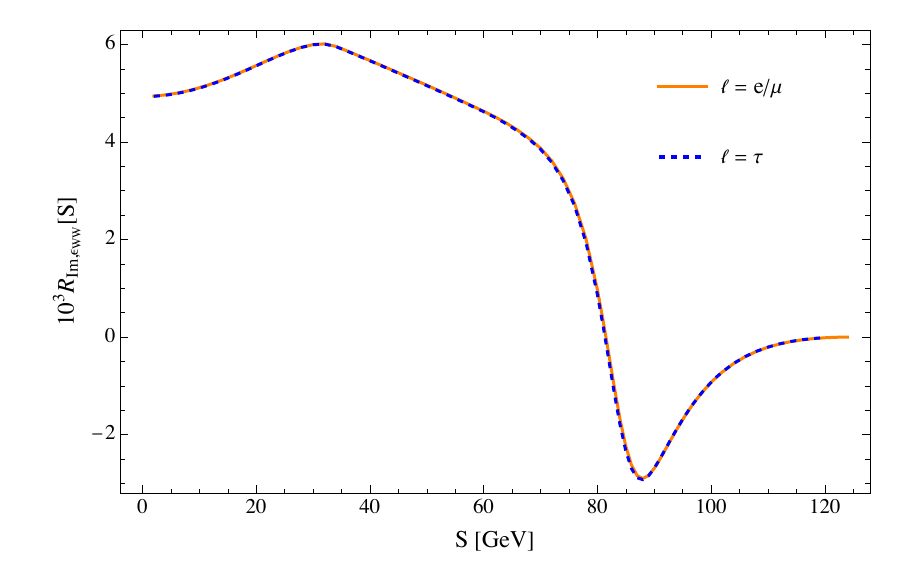}{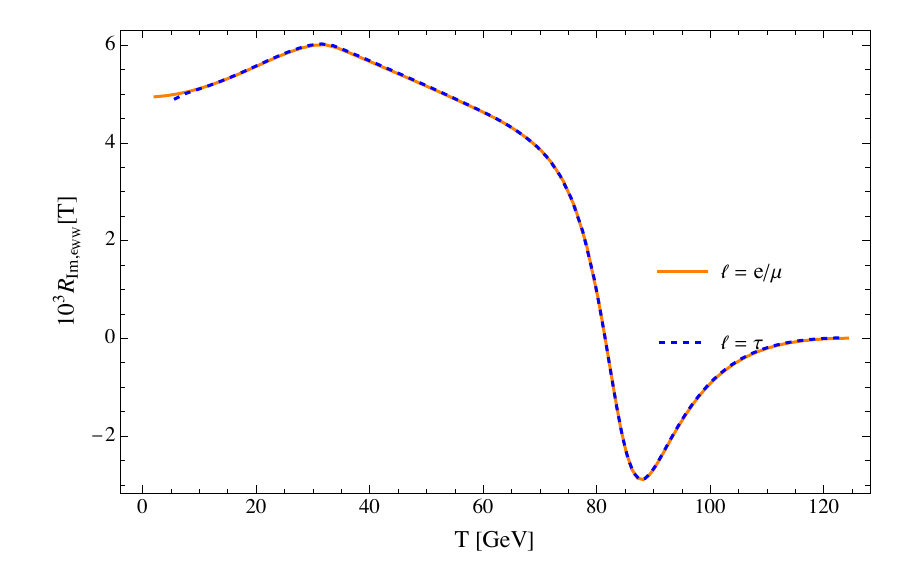}{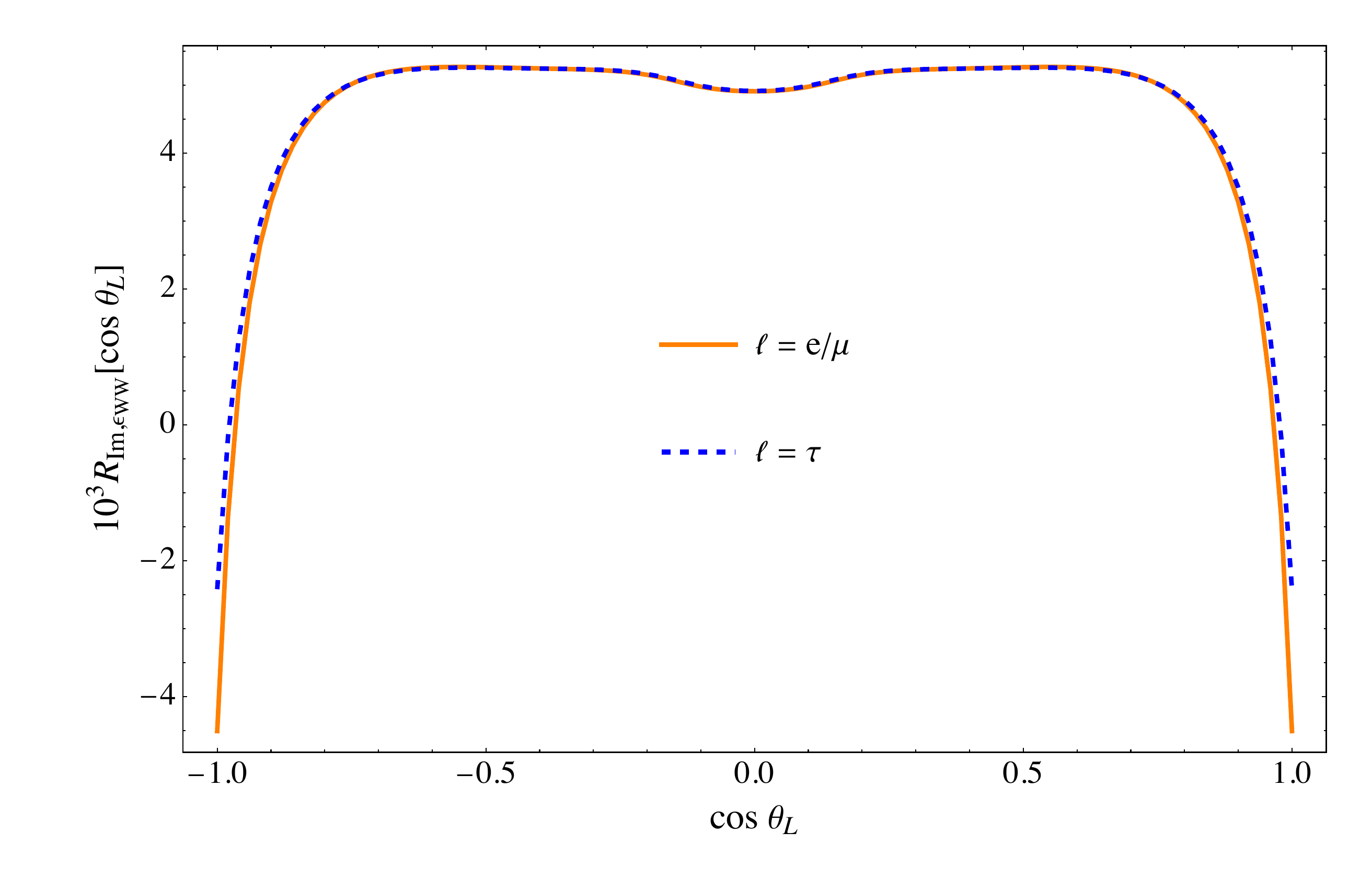}
  \caption{Same as figure~\ref{fig:kappa-w-stu}, but for $\operatorname{Im}\epsilon_{WW}$.}
  \label{fig:ww-even-im-stu}
\end{figure}

\begin{figure}[tp]
  \centering
  \figuretriptych{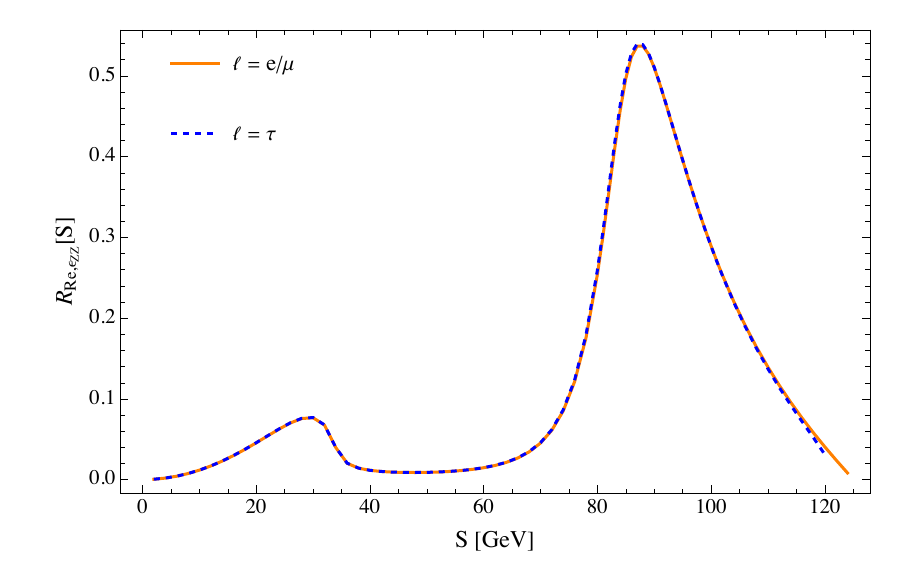}{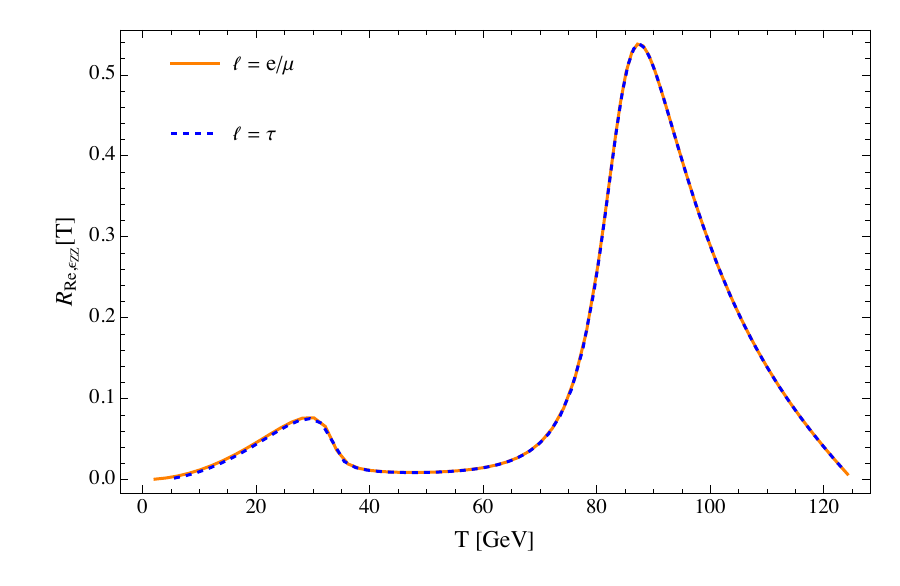}{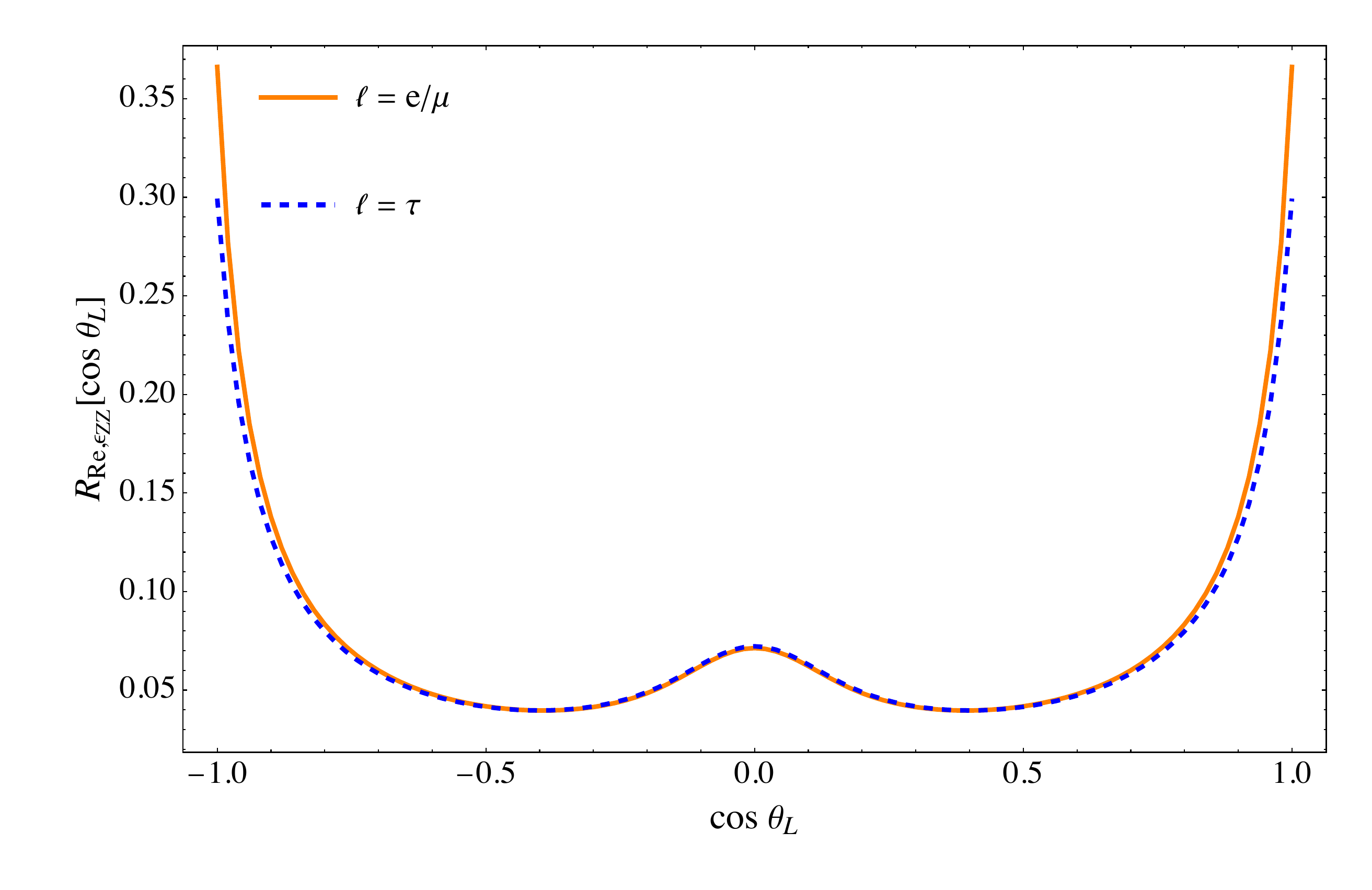}
  \caption{Same as figure~\ref{fig:kappa-w-stu}, but for $\operatorname{Re}\epsilon_{ZZ}$.}
  \label{fig:zz-even-re-stu}
\end{figure}

\begin{figure}[tp]
  \centering
  \figuretriptych{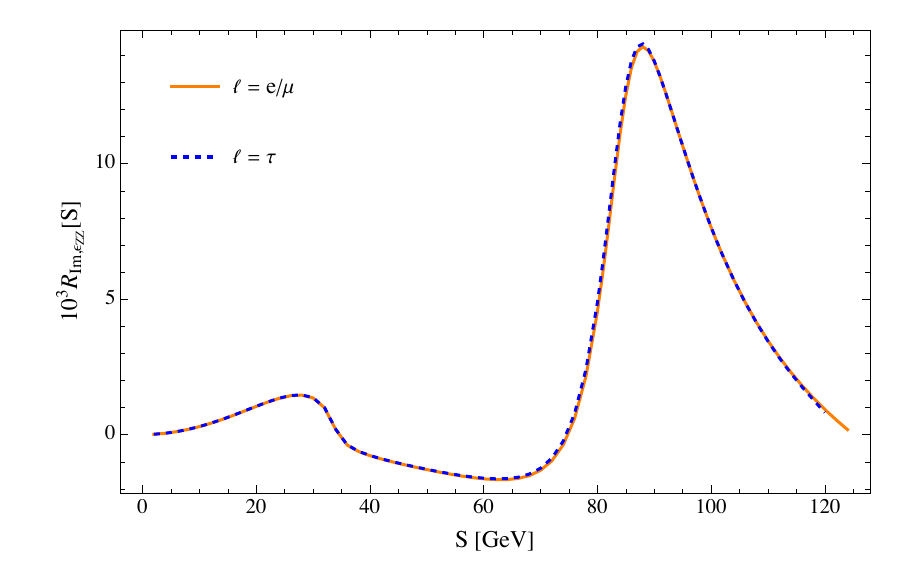}{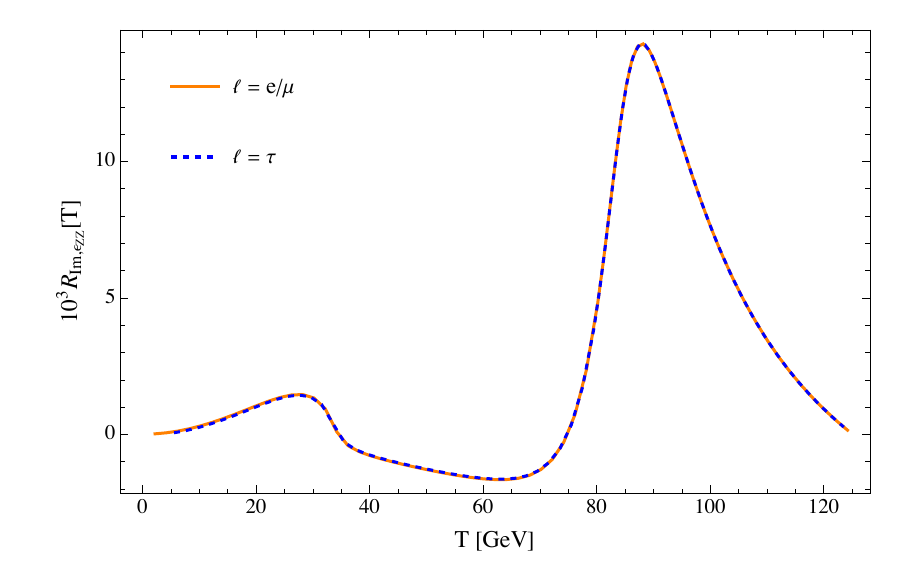}{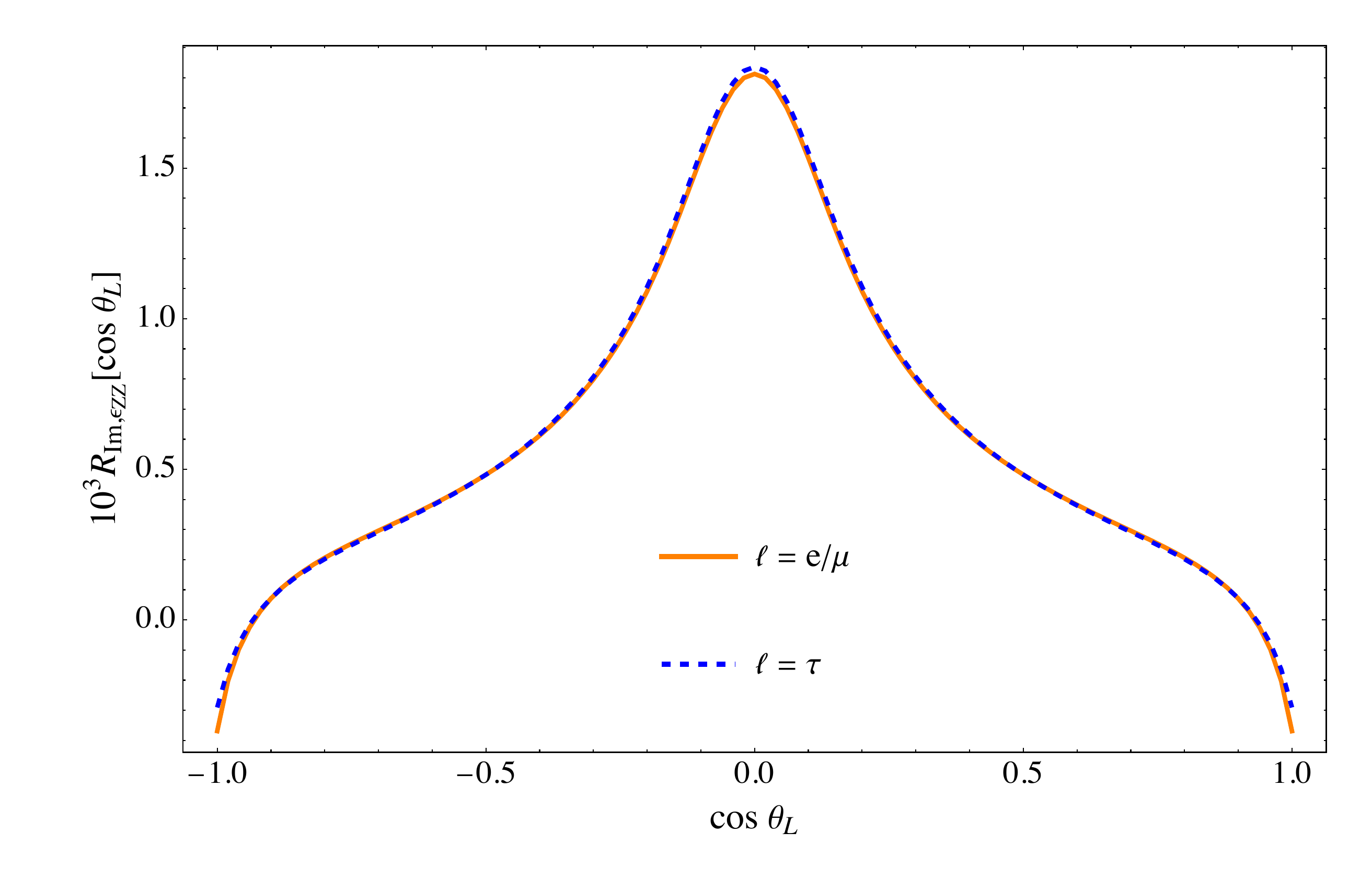}
  \caption{Same as figure~\ref{fig:kappa-w-stu}, but for $\operatorname{Im}\epsilon_{ZZ}$.}
  \label{fig:zz-even-im-stu}
\end{figure}

The dilepton mass distribution also provides complementary sensitivity to the CP-even tensor couplings. As shown in figures~\ref{fig:ww-even-re-stu} and~\ref{fig:zz-even-re-stu}, the partial decay rate in the \(20<T<40\,\mathrm{GeV}\) bin is more sensitive to \(\operatorname{Re}\epsilon_{WW}\), whereas the \(86<T<90\,\mathrm{GeV}\) bin is more sensitive to \(\operatorname{Re}\epsilon_{ZZ}\). A comparison of these two mass regions therefore helps distinguish momentum-dependent modifications of the \(hWW\) and \(hZZ\) interactions. These specific regions thus represent the most promising targets for experimental searches for such new physics. In contrast, the imaginary parts of the CP-even tensor couplings produce substantially smaller responses (figures~\ref{fig:ww-even-im-stu} and~\ref{fig:zz-even-im-stu}), making them more challenging to probe experimentally.
\begin{figure}[tp]
  \centering
  {\figurepanel[0.33\linewidth]{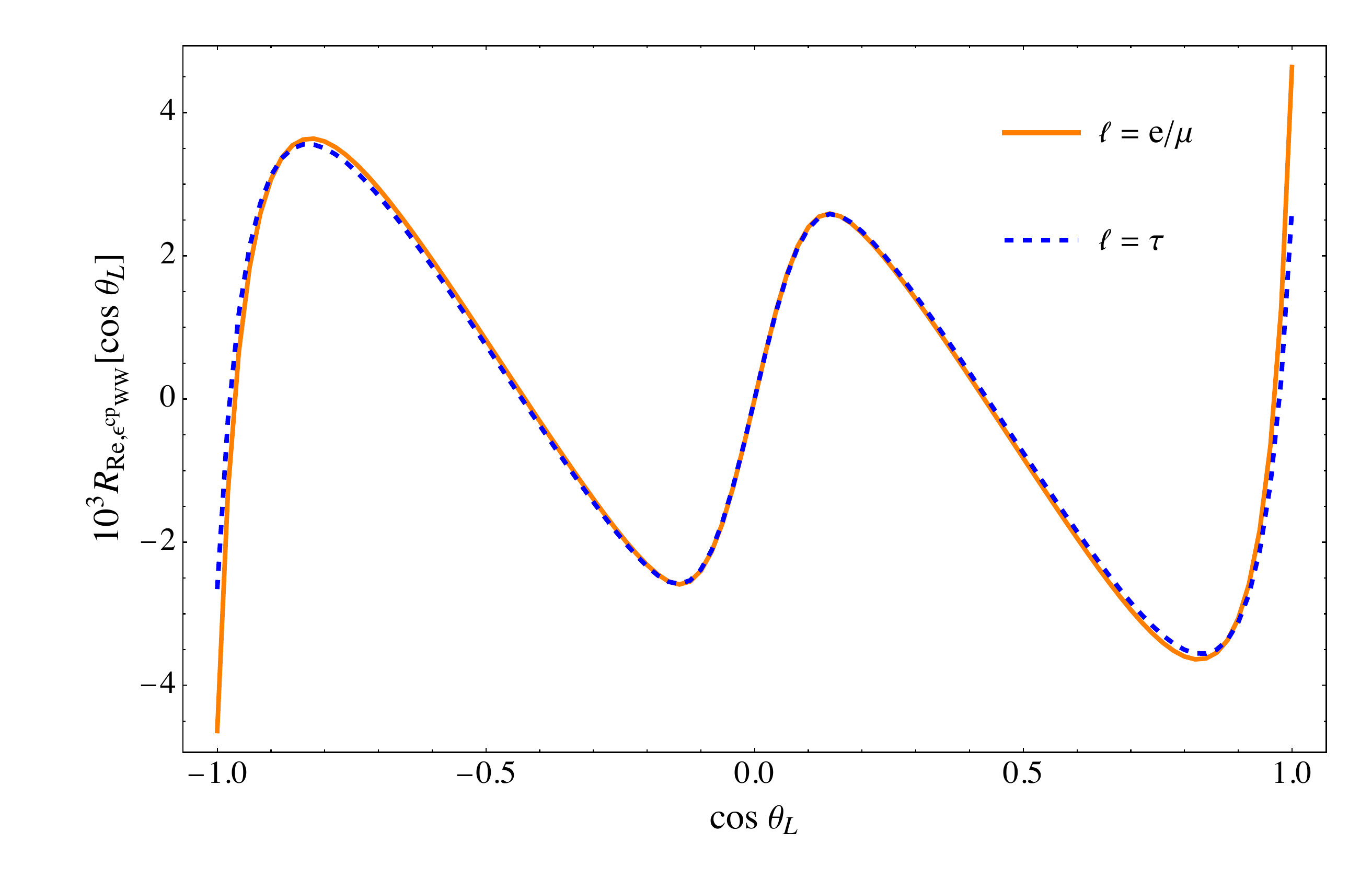}}%
  \hspace{0.04\linewidth}%
  {\figurepanel[0.33\linewidth]{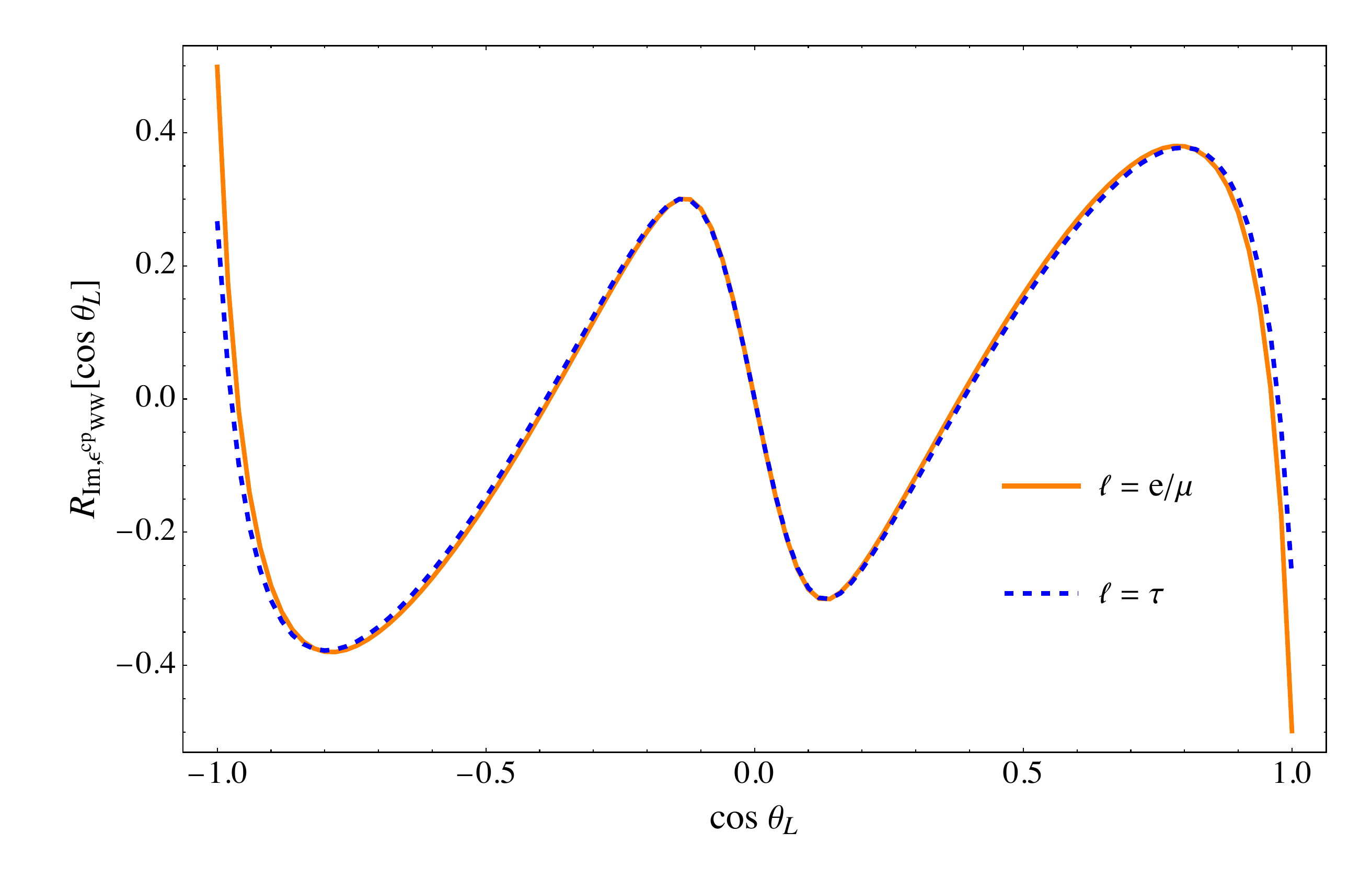}}
  \caption{$R_\xi$ of the angular distribution to the CP-odd
  tensor couplings of the \(WW\) interaction. The left and right
  panels show the responses to the real and imaginary parts,
  respectively. Solid orange and dashed blue curves represent
  the \(e/\mu\) and \(\tau\) channels, respectively.}
  \label{fig:cp-odd-ww}
\end{figure}

\begin{figure}[tp]
  \centering
  {\figurepanel[0.33\linewidth]{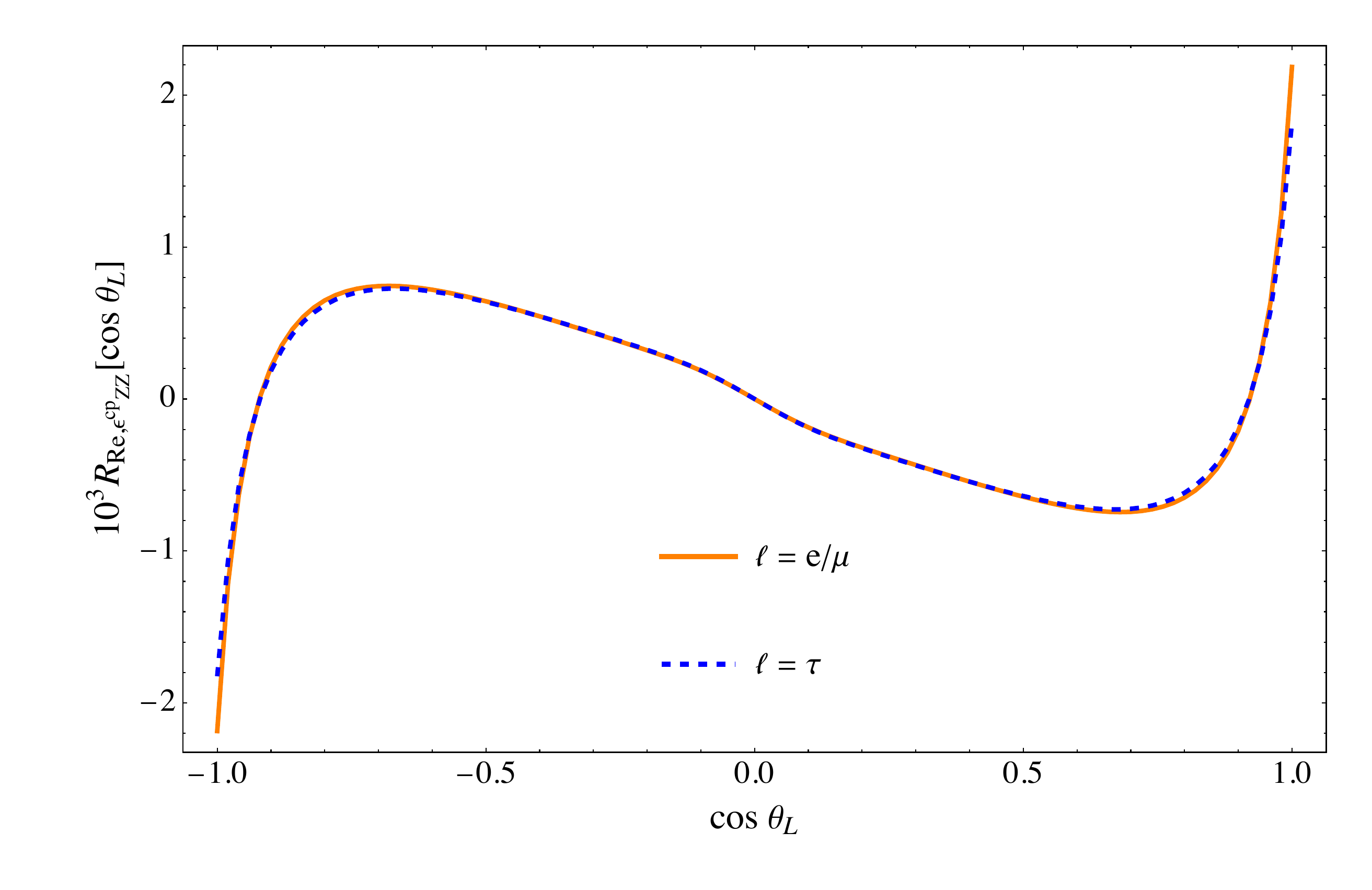}}%
  \hspace{0.04\linewidth}%
  {\figurepanel[0.33\linewidth]{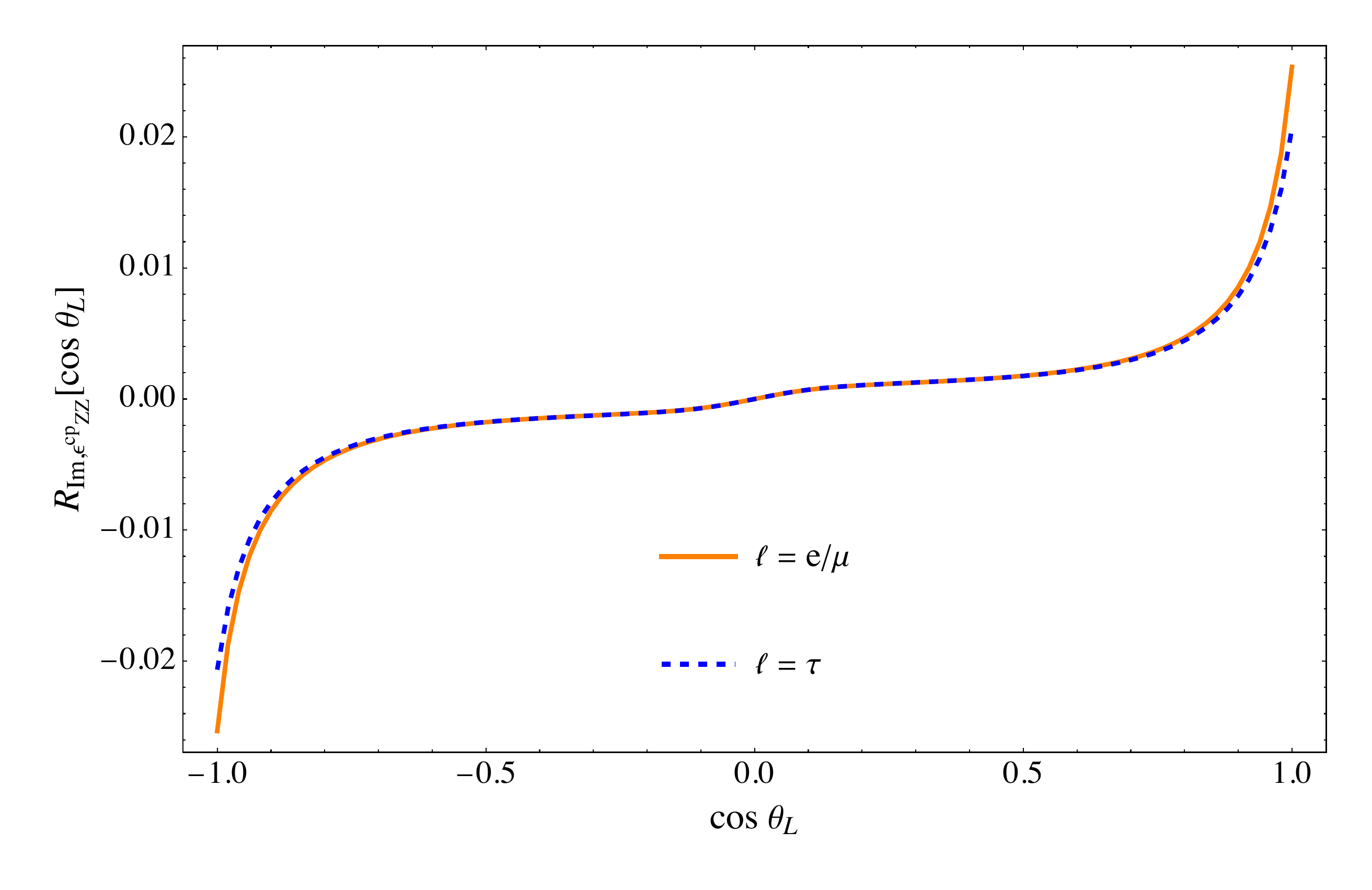}}
  \caption{Same as figure~\ref{fig:cp-odd-ww}, but for the $ZZ$ interaction.}
  \label{fig:cp-odd-zz}
\end{figure}

At leading order, the CP-odd tensor couplings do not
contribute to the $S$ and $T$ distributions because
their interference with the SM amplitude cancels upon
angular integration. They do, however, induce an
asymmetry in the angular distribution under
$\cos\theta_L\to-\cos\theta_L$. This asymmetry is related to the energy ordering of the oppositely charged leptons in the Higgs rest frame, providing a CP-sensitive observable~\cite{Soni:1993jc}.

Among the four components shown in figure~\ref{fig:cp-odd-ww} and figure~\ref{fig:cp-odd-zz}, $\mathrm{Im}\,\epsilon^{\mathrm{CP}}_{WW}$ gives the largest antisymmetric response.
As shown in the right panel of figure~\ref{fig:cp-odd-ww}, the magnitude of this response is small near $|\cos\theta_L|\simeq 0.4$, where the SM angular distribution peaks, but becomes substantially larger around $|\cos\theta_L|\simeq 0.8$. The response changes sign within each hemisphere, leading to partial cancellations upon integration over broad angular intervals. Comparing the decay rates in angular bins related by $\cos\theta_L\to-\cos\theta_L$ while accounting for these sign changes could improve the sensitivity to CP-odd interactions.

\section{Conclusions}\label{sec:conclusion}

We have investigated the sensitivity of the decay $h\to\ell^-\ell^+\nu_j\bar\nu_j$ to the strengths,
tensor structures, and CP properties of the $hWW$ and $hZZ$ interactions. A Fierz rearrangement of the CC amplitude allows us to express both the CC and NC amplitudes in terms of charged-lepton and neutrino pairs. Integrating over the neutrino polar angle and the relative azimuth of the two decay planes yields the joint distribution in the $T$, $S$, and $\cos\theta_L$. This distribution provides a basis for probing both Higgs vertices through invariant mass spectra and angular correlations.

The SM distributions in the $\tau$ and $e/\mu$ channels have similar shapes over most of phase space. The lepton-mass effects become more pronounced near the dilepton threshold and the endpoints of the angular distribution.
These predictions provide an SM baseline for tests of lepton flavor universality in Higgs decays.

The distinct kinematic dependences of the $WW$, $ZZ$, and $WZ$ contributions give rise to complementary sensitivity to $\kappa_{WW}$ and $\kappa_{ZZ}$ across the dilepton invariant mass spectrum. The region $40\lesssim T\lesssim70\,\mathrm{GeV}$ primarily probes $\kappa_{WW}$, whereas the region near the $Z$ resonance is more sensitive to $\kappa_{ZZ}$. Just below the $Z$ pole, the responses to the two couplings have opposite signs, illustrating how interference helps distinguish modifications of the $hWW$ vertex from those of the $hZZ$ vertex.

For the CP-even tensor couplings, the dilepton mass regions $20<T<40\,\mathrm{GeV}$ and $86<T<90\,\mathrm{GeV}$ provide complementary sensitivity to $\operatorname{Re}\epsilon_{WW}$ and
$\operatorname{Re}\epsilon_{ZZ}$, respectively.
The corresponding responses to the imaginary parts are substantially smaller. Measurements in these two windows could help distinguish momentum-dependent modifications of the $hWW$ and $hZZ$ vertices induced by loop corrections or by physics BSM.

The CP-odd tensor couplings induce an antisymmetric component in the $\cos \theta_L$ distribution.
The resulting angular asymmetry remains small, limiting the sensitivity of this channel to CP-violating interactions.

At the LHC, the dilepton invariant mass spectrum provides a direct probe of modifications to $hWW$ and $hZZ$ interactions, although large backgrounds limit the achievable sensitivity~\cite{CMS:2022uhn}. At future $e^+e^-$ Higgs factories such as the CEPC, the Higgs four-momentum could be reconstructed using the recoil method~\cite{Chen:2016zpw,An:2018cepc}, allowing measurements of the neutrino-pair invariant mass spectrum and the $\cos\theta_L$ distribution. Our results identify complementary kinematic regions for probing the strengths and tensor structures of the two Higgs vertices through differential measurements.

\appendix
\section{Amplitude tensors for nonzero charged-lepton mass}
\label{app:amplitude-details}

With $v_F=(\sqrt{2}G_F)^{-1/2}$, the unitary-gauge propagator numerator
and the real electroweak couplings are
\begin{equation}
\begin{aligned}
U_V^{\alpha\beta}(q)&=g^{\alpha\beta}-\frac{q^\alpha q^\beta}{m_V^2},
&s_W^2&=1-\frac{m_W^2}{m_Z^2}, &g_W^\ell&=\frac{\sqrt{2}\,m_W}{v_F}, \\
g_Z^{\nu_L}&=\frac{m_Z}{v_F},
&g_Z^{\ell_L}&=2g_Z^{\nu_L}\bigl(-\tfrac12+s_W^2\bigr),
& g_Z^{\ell_R}&=2g_Z^{\nu_L}s_W^2 .
\end{aligned}
\label{eq:EW-couplings}
\end{equation}

Let $T_V$ stand for $T_W$ or $T_{Z,a}$, with $a$ fixed in the
neutral-current channel. In its metric coefficient ($G_1$ or $F_1^a$),
let $C_{V,0}$ denote the full double-pole term and $C_{V,i}$ the full
single-pole term proportional to $1/P_{Vi}$. Writing $U_i=U_V(q_{Vi})$,
the tensor including the propagator numerators is
\begin{equation}
\begin{aligned}
\widetilde T_V^{\alpha\beta}
=T_V^{\alpha\beta}
 + C_{V,0}\bigl(U_1^{\alpha\rho}g_{\rho\sigma}
                         U_2^{\sigma\beta}-g^{\alpha\beta}\bigr)+\sum_{i=1}^2 C_{V,i}\bigl(U_i^{\alpha\beta}-g^{\alpha\beta}\bigr).
\end{aligned}
\label{eq:dressed-tensors}
\end{equation}
The momentum tensors $K_{V,3}$ and $K_{V,4}$ are transverse to
$q_{V1}$ in their first index and to $q_{V2}$ in their second.
The single-pole terms vanish for the numerical inputs used here because
the $hVff$ contact couplings are set to zero.

For unpolarized charged leptons, the spin sums are
$\rho_-=\slashed p_1+m_\ell$ and $\rho_+=\slashed p_2-m_\ell$.
For two charged-lepton operators $A^\mu$ and $B^\mu$, define
\begin{align}
L_{\mu\nu}&=\operatorname{Tr}
 [\slashed p_3\gamma_\mu P_L\slashed p_4\gamma_\nu P_L],\\
\mathcal I[A,B]&=L_{\mu\nu}\operatorname{Tr}
 [\rho_- A^\mu\rho_+\,\overline B^\nu],\quad
\overline B^\nu=\gamma^0(B^\nu)^\dagger\gamma^0 .
\label{eq:spin-traces}
\end{align}

Writing $\mathcal O_V^\mu=\sum_{a=L,R}
\mathcal C_{V,a}^{\mu\lambda}\gamma_\lambda P_a$ gives
\begin{align}
\mathcal C_{W,L}^{\mu\lambda}
={}&-\frac{m_W^2}{v_F}\Bigl[
       \widetilde T_W^{\mu\lambda}+\widetilde T_W^{\lambda\mu}
       -g^{\mu\lambda}g_{\alpha\beta}\widetilde T_W^{\alpha\beta}
       -i\epsilon_\alpha{}^\mu{}_\beta{}^\lambda
              \widetilde T_W^{\alpha\beta}\Bigr],\\
\mathcal C_{W,R}^{\mu\lambda}
={}&0,\qquad
\mathcal C_{Z,a}^{\mu\lambda}=\frac{2m_Z^2}{v_F}
                                      \widetilde T_{Z,a}^{\lambda\mu}.
\label{eq:chiral-amplitude-tensors}
\end{align}

For $\eta_L=+1$, $\eta_R=-1$ and $\epsilon^{0123}=+1$,
the charged-lepton tensor is
\begin{align}
Q_{\lambda\rho}^{ab}
=2\delta_{ab}\bigl[p_{1\lambda}p_{2\rho}+p_{1\rho}p_{2\lambda}
                     -g_{\lambda\rho}(p_1\cdot p_2)
-i\eta_a\epsilon_{\lambda\rho\alpha\beta}
                          p_1^\alpha p_2^\beta\bigr]-2m_\ell^2(1-\delta_{ab})g_{\lambda\rho}.
\label{eq:charged-lepton-tensor}
\end{align}

The last term gives the interference between opposite charged-lepton
chiralities. For $V,V'=W,Z$, the finite-mass contraction entering
the squared amplitude is
\begin{equation}
\mathcal I[\mathcal O_V,\mathcal O_{V'}]
 =L_{\mu\nu}\sum_{a,b=L,R}\mathcal C_{V,a}^{\mu\lambda}
           \bigl(\mathcal C_{V',b}^{\nu\rho}\bigr)^*Q_{\lambda\rho}^{ab}.
\label{eq:analytic-spin-contraction}
\end{equation}

\section{Four-body phase space and normalization}
\label{app:phase-space}

Factorizing the decay into $P\to k+r$, $k\to p_1+p_2$, and
$r\to p_3+p_4$ gives~\cite{Zhang:2026nao}
\begin{equation}
\begin{aligned}
d\Phi_4=\frac{d(T^2)\,d(S^2)}{(2\pi)^2}\,d\Phi_2(P;k,r) d\Phi_2(k;p_1,p_2)\,d\Phi_2(r;p_3,p_4),
\end{aligned}
\label{eq:phase-space-recursion}
\end{equation}
where $\boldsymbol p_a$ is evaluated in the rest frame of $Q$.
Integrating over the pair flight direction in the Higgs rest frame and
the common azimuth about that axis gives $4\pi$ and $2\pi$,
respectively. With $p_\ell p_\nu=ST\beta_\ell/4$ and
$d\Gamma^{(\ell)}=\mathcal K\,d\Phi_4/(2m_h)$ for $j=\ell$, we obtain
\begin{equation}
\frac{d^5\Gamma^{(\ell)}}
{d(S^2)\,d(T^2)\,d\cos\theta_L\,
 d\cos\theta_\nu\,d\phi}
=
\frac{p\beta_\ell}{4(4\pi)^6m_h^2}
\mathcal{K}.
\end{equation}
The Jacobian $d(S^2)\,d(T^2)=4ST\,dS\,dT$ then gives
$J(S,T)=ST\beta_\ell p/[(4\pi)^6m_h^2]$.

\bibliographystyle{JHEP}
\bibliography{mainre_en_refs}

\end{document}